%% file: main.tex
\documentclass[journal]{IEEEtran}
\usepackage[T1]{fontenc}
\usepackage{amsmath,amssymb}
\usepackage{graphicx}
\usepackage{booktabs,tabularx,array}
\usepackage{cite}
\usepackage{url}
\usepackage[hidelinks]{hyperref}

\newcommand{\authorphoto}[1]{%
    \includegraphics[
        width=1.0in,
        height=1.25in,
        keepaspectratio,
        clip
    ]{figures/authors/#1}%
}
\makeatletter
\def\@IEEEBIOskipN{1\baselineskip}
\makeatother

\begin{document}
\title{AXN: an agent interconnection and exchange network architecture}
\author{SHAO Zihao\textsuperscript{1}, SUN Zhengjie\textsuperscript{1}, CHEN Juanjuan\textsuperscript{1}, WANG Jiasen\textsuperscript{1}, LIU Hui\textsuperscript{1}, LI Chunfeng\textsuperscript{1}, WANG Shuo\textsuperscript{1}\textsuperscript{,2}, HUANG Tao\textsuperscript{1}\textsuperscript{,2}, XIE Renchao\textsuperscript{1}\textsuperscript{,2}, LIU Yunjie\textsuperscript{1}\textsuperscript{,2}\thanks{\protect\textsuperscript{1} Purple Mountain Laboratories, Nanjing 211111, China}\thanks{\protect\textsuperscript{2} State Key Laboratory of Networking and Switching Technology, Beijing University of Posts and Telecommunications, Beijing 100876, China}}
\maketitle

\begin{abstract}
To address protocol heterogeneity, limited cross-domain collaboration, and insufficient service assurance in heterogeneous agent interconnection, an agent interconnection and exchange network (AXN) architecture was proposed. First, representative agent communication protocols, including Model Context Protocol (MCP) and Agent2Agent (A2A), as well as agent interconnection technologies were reviewed, and the major challenges were analyzed. Second, AXN architecture comprising the Agent eXchange Platform (AXP), Agent eXchange Gateway (AXG), and deterministic network infrastructure was designed, and the key technologies of the agent interconnection and exchange network were systematically analyzed. Finally, a prototype system was developed to verify the key functions and performance of the AXN. The results showed that both agent registration and deregistration achieved a success rate of 100\%. With 1,000 agents, the semantic addressing success rate remained at 100\%, and the average latency was 183.42 ms. The proposed architecture can provide fundamental support for large-scale heterogeneous agent interconnection and cross-domain collaboration in open environments.
\end{abstract}

\begin{IEEEkeywords}
heterogeneous agent interconnection; agent interconnection and exchange network; heterogeneous protocols; semantic addressing; cross-domain collaboration
\end{IEEEkeywords}

\nocite{ref01,ref02,ref03,ref04,ref05,ref06,ref07,ref08,ref09,ref10,ref11,ref12,ref13,ref14,ref15,ref16,ref17,ref18,ref19,ref20,ref21,ref22,ref23,ref24,ref25,ref26,ref27,ref28,ref29,ref30,ref31,ref32,ref33,ref34,ref35,ref36}

\input{sections/01_introduction}
\input{sections/02_background_related_work}
\input{sections/03_architecture}
\input{sections/04_key_mechanisms}
\input{sections/05_experimental_evaluation}
\input{sections/06_application_scenarios}
\input{sections/07_conclusion}

\bibliographystyle{IEEEtran}
\bibliography{references}

\input{sections/08_author_biographies}
\end{document}

%% file: sections/01_introduction.tex
\section{Introduction}

\label{sec:01_introduction}

Large language model (LLM)-powered agents are evolving from isolated task executors into autonomous entities capable of perception, decision-making, and collaborative execution. Emerging applications, such as interenterprise supply chain coordination, power grid fault mitigation, and multi-robot cooperation, increasingly rely on interactions among agents operating across organizational boundaries, administrative domains, and heterogeneous technology stacks. This evolution has given rise to the vision of the Internet of Agents (IoA), which seeks to establish a common interconnection infrastructure that enables large-scale connectivity, dynamic discovery, and collaborative orchestration in open environments \cite{ref01}.

Against this backdrop, agent interconnection has attracted growing attention from both academia and industry. According to a report released by Cloudflare in September 2026, the daily volume of AI agent-generated requests on its network increased by more than 1,700\% over the preceding year \cite{ref02}, highlighting the rapid growth of agent-driven network interactions. As agent interactions evolve from individual tool invocation toward cross-platform and cross-domain collaboration, their increasing complexity places more stringent requirements on protocol interoperability, dynamic capability discovery, and quality-of-service (QoS) assurance. Several communication protocols have emerged to address different aspects of these requirements. The Model Context Protocol (MCP), introduced by Anthropic, standardizes interactions between agents and external tools or resources \cite{ref03}. Google's Agent2Agent (A2A) protocol facilitates task-oriented collaboration among heterogeneous agents \cite{ref04}, whereas the Agent Communication Protocol (ACP), developed within IBM's BeeAI initiative, supports inter-agent messaging and coordination \cite{ref05}. The Agent Network Protocol (ANP) further explores decentralized identity management and agent discovery through decentralized identifiers (DIDs) and JSON-LD-based descriptions \cite{ref06}.

Despite these advances, two fundamental architectural challenges remain. First, existing protocols differ substantially in interaction patterns, discovery mechanisms, communication models, and security frameworks \cite{ref07}, \cite{ref08}. Under a direct pairwise integration model, interconnecting $N$ agent domains and supporting interoperability among $M$ protocol types incur complexities of $O(N^2)$ and $O(M^2)$, respectively, limiting scalability as the agent ecosystem expands. Second, application layer task requirements remain largely decoupled from underlying network resources. Consequently, task-level QoS requirements cannot readily be translated into enforceable network policies, critical control flows lack differentiated service assurance, and location-dependent agent identification may compromise session continuity during agent migration. Although MCP and A2A primarily address application layer tool invocation and agent collaboration, conventional API gateways and service registries typically focus on service governance within individual platforms or administrative domains. These approaches, in isolation, provide limited support for cross-domain capability exchange, collaborative task scheduling, and coordinated network resource allocation. Addressing these challenges requires a unified exchange and coordination infrastructure that bridges application layer agent interactions and underlying network resources while maintaining compatibility with existing protocols.

\begin{figure}[!t]
\centering
\includegraphics[width=\columnwidth,height=0.62\textheight,keepaspectratio]{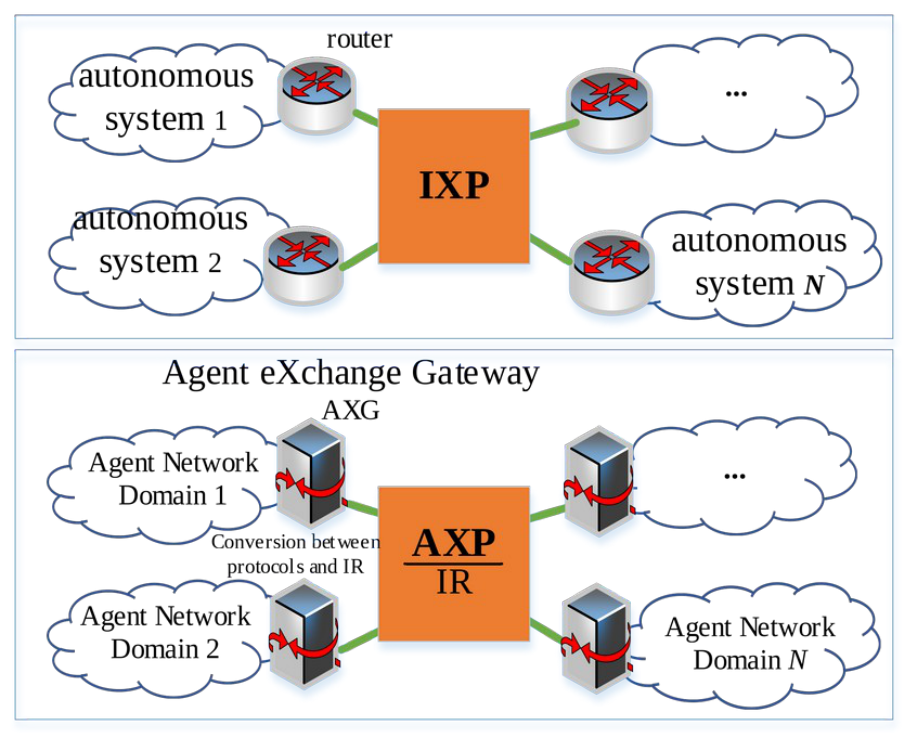}
\caption{Analogy between IXP and AXP}
\label{fig:1}
\end{figure}

The Internet Exchange Point (IXP) paradigm provides a promising architectural foundation for addressing these challenges. By enabling autonomous systems to interconnect through a shared exchange infrastructure, IXP can reduce the complexity of physical interconnections from $O(N^2)$ to $O(N)$ relative to a full-mesh topology \cite{ref09}. This paradigm motivates a unified-access and shared-exchange model for agent interconnection, as illustrated in Fig.~\ref{fig:1}. Beyond connectivity exchange, several complementary networking technologies provide the technical foundations for cross-layer coordination. Segment Routing over IPv6 (SRv6) enables explicit path programming through segment identifiers (SIDs) and the Segment Routing Header (SRH), while its locator--function--argument structure allows network locations, processing behaviors, and associated parameters to be encoded within SIDs \cite{ref10}. Deterministic networking supports bounded latency and jitter through resource reservation and cyclic queuing, while enhancing transmission reliability through packet replication and elimination \cite{ref11}. Furthermore, wide-area remote direct memory access (RDMA) can facilitate high-throughput, low-overhead data transfers for long-context synchronization and large-scale memory-state exchange \cite{ref12}, \cite{ref13}. Together, the IXP paradigm and these complementary technologies provide the architectural and technical foundations for scalable interconnection, programmable forwarding, deterministic transport, and efficient data exchange, thereby enabling coordinated interactions between agents and network resources.

This paper proposes an agent interconnection and exchange network (AXN) architecture that extends the IXP paradigm beyond connectivity exchange to encompass the coordinated exchange of agent identities, capabilities, tasks, and network QoS requirements. AXN comprises three principal components: an Agent eXchange Platform (AXP), Agent eXchange Gateway (AXG), and an integrated optical--electrical deterministic network. The AXP provides unified registration, capability discovery, authentication and authorization, collaborative orchestration, and network policy generation. AXG enable heterogeneous agent access, protocol conversion through an intermediate representation (IR), semantic addressing, and data forwarding. The underlying deterministic network enforces transport policies and provides network state feedback. Together, these components establish a closed-loop operating framework that integrates control and orchestration, access and forwarding, deterministic transport, and state feedback, thereby bridging application layer collaboration and network layer resource management. The main contributions of this paper are summarized as follows.

\textbf{1) An agent interconnection and exchange network architecture (AXN) is proposed.} Inspired by the IXP paradigm, AXN introduces a unified exchange infrastructure that integrates agent interconnection, capability exchange, collaborative orchestration, and network resource coordination. Through the functional separation of control and orchestration, heterogeneous access and forwarding, and deterministic transport, AXN accommodates diverse agent protocols while enabling task-driven network resource management. The resulting architecture provides a common foundation for scalable heterogeneous agent interconnection and cross-domain collaboration.

\textbf{2) Key enabling mechanisms and associated research directions are systematically investigated.} To support large-scale heterogeneous agent interconnection and cross-domain collaboration in open environments, five technical areas are investigated, i.e., automated registration and discovery, collaborative orchestration, cross-domain scheduling, heterogeneous protocol conversion, and trust and security assurance. For each area, the required capabilities and limitations of existing approaches are identified, and potential solutions leveraging semantic understanding, knowledge graphs, intelligent decision-making, and deterministic networking are discussed. Future directions toward scalable, dynamic, and trustworthy autonomous operation are also outlined.

\textbf{3) An AXN prototype is implemented and experimentally evaluated.} The prototype is deployed over a cross-domain deterministic network to evaluate representative functions, including unified agent access, semantic addressing, and cross-domain scheduling. Experimental results provide preliminary evidence of the architectural feasibility and cross-domain interconnection capabilities of AXN, establishing a foundation for further investigations into large-scale heterogeneous agent collaboration, end-to-end QoS assurance, and autonomous network control.

%% file: sections/02_background_related_work.tex
\section{BACKGROUND AND RELATED WORK}

\label{sec:02_background_related_work}

\subsection{Agent Communication Protocols and Standards}

Existing agent protocols can be broadly classified into two categories, i.e., context access and inter-agent collaboration \cite{ref08}. The first group focuses on standardizing how agents access external tools, resources, and contextual information. The Model Context Protocol (MCP) adopts JSON-RPC 2.0 to define standardized interactions involving tools, resources, and prompts \cite{ref03}. Complementing MCP, the agents.json specification enables websites to expose machine-readable descriptions of agent-accessible capabilities, authentication requirements, and task workflows, alongside OpenAPI-based API descriptions. This allows LLM-based agents to discover website capabilities, interpret available APIs, and execute predefined workflows, thereby facilitating interactions between conventional Web services and agent ecosystems \cite{ref14}.

The second group focuses on communication and task coordination among heterogeneous agents. Google's Agent2Agent (A2A) protocol introduces Agent Cards, Tasks, and Artifacts to support capability discovery and collaboration on long-running tasks \cite{ref04}. The Agent Communication Protocol (ACP) provides REST-based asynchronous messaging and streaming interactions among agents \cite{ref05}. The Agent Network Protocol (ANP), in turn, adopts a decentralized identity mechanism aligned with the W3C Decentralized Identifiers (DID) specification \cite{ref15} and leverages JSON-LD to provide semantic descriptions of agent capabilities and services. By comparing these protocols in terms of interaction patterns, discovery mechanisms, communication modes, and security models, Ehtesham et al. \cite{ref07} identified their respective characteristics and proposed a progressive adoption roadmap spanning MCP, ACP, A2A, and ANP. Meanwhile, LMOS further supports agent interconnection across application, transport, and identity and security layers \cite{ref16}.

Beyond individual protocol specifications, several industry initiatives have sought to extend the scope of agent interconnection. The Open Agentic Schema Framework (OASF) \cite{ref17}, Service Logic Interface Module (SLIM) \cite{ref18}, and a nine-layer IoA protocol stack \cite{ref19} address complementary requirements, including standardized skill descriptions, low-latency secure messaging, and semantic interactions, respectively. In China, the Agent Interconnection Protocol (AIP) \cite{ref20}, Internet of Agents Open Network Protocol (AONP) \cite{ref21}, and Model-Agent-Protocol (MAP) framework \cite{ref22} explore general-purpose agent interconnection, semantic routing and multimodal communication, and network-oriented protocol enhancements, respectively. Collectively, these efforts are expanding the scope of agent communication from basic message exchange toward standardized capability representation, semantic interaction, and cross-domain collaboration among agents, humans, LLMs, and external tools.

\subsection{Agent Interconnection Architectures}

While communication protocols define how agents exchange information and invoke capabilities, architectural research focuses on how heterogeneous agents are organized, discovered, and coordinated across platforms and administrative domains. Wang et al. \cite{ref01} proposed an IoA architecture that integrates agent registration, capability publication, task discovery, communication negotiation, and collaborative execution into a unified interconnection framework. By extending conventional service discovery mechanisms to autonomous agent entities, the architecture emphasizes unified resource directories for managing heterogeneous agents deployed across cloud, edge, end-device, and embodied environments.

At the application layer, several frameworks have explored the organization and orchestration of multi-agent systems. AutoGen \cite{ref23} provides a general-purpose framework for multi-agent communication and orchestration, enabling information exchange, task coordination, and dynamic decision-making among agents with diverse capabilities. Hong et al. \cite{ref24} introduced MetaGPT, a metaprogramming framework for LLM-based multi-agent collaboration that facilitates structured task decomposition and coordinated execution through role specialization, structured communication, and iterative feedback. Aminiranjbar et al. \cite{ref25} investigated agent composition over the open Internet, leveraging directory services, gateway proxies, and task orchestration to facilitate interactions among distributed agents. Duan \cite{ref26} proposed a service-oriented virtualization-based architecture (SOVA), which abstracts agent capabilities and network resources into composable services to facilitate cross-domain interoperability. Other frameworks, including AgentNet \cite{ref27} and MasRouter \cite{ref28}, further investigate role assignment and message routing mechanisms within multi-agent systems, addressing the organization and coordination of agent interactions.

Meanwhile, industry has advanced the development of cross-domain agent collaboration architectures and supporting infrastructure. China Mobile proposed the AI-agent Communication Network (ACN) architecture, emphasizing identity authentication, autonomous networking, and multi-agent task orchestration \cite{ref29}. Huawei and other organizations proposed a four-layer architecture comprising application, management and control, connectivity, and physical network layers, providing an integrated framework for agent services and network infrastructure \cite{ref30}. At the standardization level, China's national guidance documents on artificial intelligence and agent interconnection address a broad range of technical aspects, including overall architecture, identity codes, identity management, agent descriptions, capability discovery, interaction mechanisms, and tool invocation \cite{ref31}.

Overall, existing research has established important foundations for agent protocol standardization, capability discovery, multi-agent orchestration, and cross-domain interaction. However, most existing approaches primarily focus on protocol-level interoperability, application-layer collaboration, or platform-specific service management. The integration of heterogeneous agent protocols through a common exchange infrastructure, particularly one that jointly supports cross-domain capability exchange, task-driven collaborative scheduling, and network-level QoS and resource coordination, remains insufficiently explored. This gap motivates the AXN architecture, which seeks to unify exchange-based agent interconnection with cross-layer coordination between application-layer agent services and underlying network resources.

%% file: sections/03_architecture.tex
\section{ARCHITECTURE OF AXN}

\label{sec:03_architecture}

\subsection{Design Principles}

AXN adopts a three-component architecture comprising the Agent eXchange Platform (AXP) as the control and orchestration plane, Agent eXchange Gateway (AXG) as the access and data plane, and an optical--electrical integrated deterministic network as the underlying transport infrastructure. The AXP is responsible for agent registration and resolution, semantic capability discovery, cross-domain authentication and authorization, service orchestration, service-level agreement (SLA) management, and network resource scheduling. AXG provide unified agent access, protocol conversion, semantic addressing, and data forwarding across heterogeneous environments. The underlying deterministic network supports bounded latency and jitter, bandwidth assurance, and enhanced transmission reliability. Through coordinated operation, these components enable a shift from conventional device connectivity and data transmission toward agent interconnection, capability composition, and service-level coordination.

To achieve this objective, AXN is designed around five principles, i.e., unified identification, capability abstraction, dynamic orchestration, deterministic service assurance, and trustworthy collaboration. These principles collectively address the challenges of heterogeneous agent representation, cross-domain capability utilization, task-driven coordination, network-level QoS assurance, and secure interactions.

\textit{1) Unified Identification.} AXN establishes a unified identification mechanism for heterogeneous agents and their associated capabilities and service instances. By maintaining consistent associations among agent identities, capability descriptions, and service endpoints, it enables cross-domain registration, resolution, and discovery while reducing dependence on platform-specific naming and addressing schemes.

\textit{2) Capability Abstraction.} AXN employs structured capability models to describe agent functions, service interfaces, operational states, and interaction requirements in a standardized manner. Through semantic descriptions and intermediate representations (IRs), heterogeneous protocol and platform-specific differences are abstracted, enabling consistent capability representation, matching, and invocation across different agent ecosystems.

\textit{3) Dynamic Orchestration.} AXN supports dynamic discovery, selection, and composition of heterogeneous agents according to task intents, capability requirements, resource availability, and network conditions. By coordinating agent capabilities with underlying computing and network resources, it enables adaptive task decomposition, collaborative execution, and cross-domain resource scheduling.

\textit{4) Deterministic Service Assurance.} AXN maps application-level QoS requirements to enforceable network policies and transport configurations. By leveraging deterministic path selection, resource reservation, traffic scheduling, and network-state monitoring, it provides differentiated transport assurance in terms of latency, bandwidth, jitter, and reliability for agent interactions with diverse service requirements.

\textit{5) Trustworthy Collaboration.} AXN integrates cross-domain identity authentication, fine-grained authorization, security policy enforcement, and operational auditing throughout the agent interconnection process. These mechanisms establish verifiable trust relationships among heterogeneous agents and administrative domains, supporting secure capability exchange and collaborative task execution in open environments.

\subsection{Architecture Design}

\begin{figure*}[!t]
\centering
\includegraphics[width=\textwidth,height=0.62\textheight,keepaspectratio]{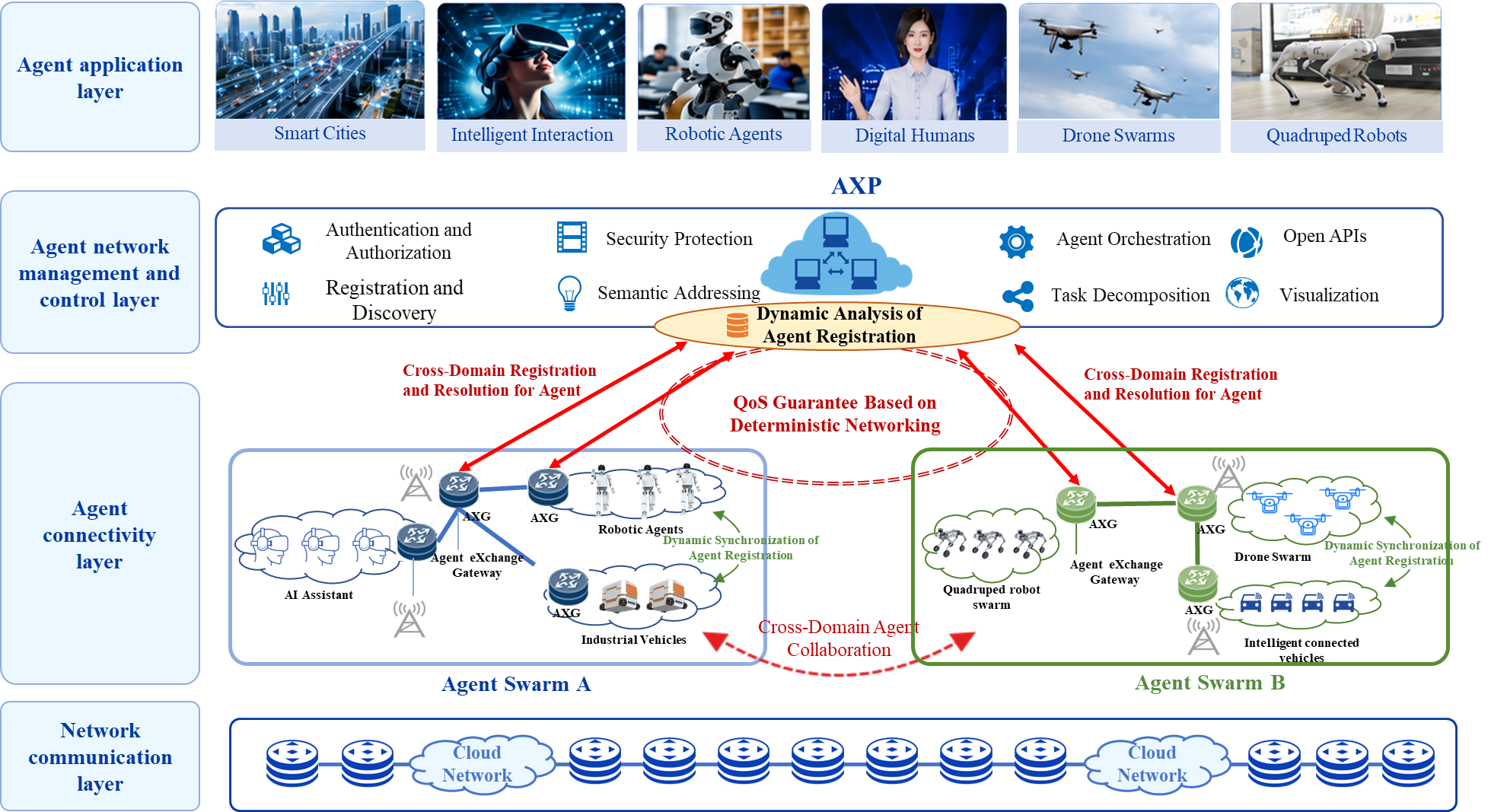}
\caption{AXN architecture}
\label{fig:2}
\end{figure*}

As illustrated in Fig.~\ref{fig:2}, the AXN architecture comprises three complementary views, i.e., a domain view, a functional layer view, and an operational workflow view. The domain view identifies five domains and their associated control entities, defining the scope of resources and entities involved in cross-domain coordination. The functional layer view decomposes the architecture into four layers, specifying the responsibilities for information collection, capability modeling, intelligent decision-making, tool invocation, control execution, and service delivery. The operational workflow view describes a five-stage process through which service requirements are interpreted, orchestration decisions are generated, coordinated actions are executed, and operational feedback is incorporated. Together, these views establish the entities to be coordinated, the functional responsibilities distributed across the architecture, and the interactions that drive its closed-loop operation. This design provides a systematic transition from architectural principles to functional implementation while preserving the distinction between agent-level coordination and underlying infrastructure operations.

\textit{1) Network communication layer.} As the underlying infrastructure layer, this layer provides transport connectivity among optical and wireless networks, computing facilities, and distributed agent access points through an optical--electrical integrated deterministic network. Based on application-specific requirements for latency, bandwidth, jitter, and reliability, it establishes end-to-end deterministic paths and allocates corresponding network resources. Resource reservation, traffic shaping, and cyclic queuing and forwarding (CQF) are employed to control transmission delay and jitter. In addition, redundant path provisioning, frame replication and elimination, and fast failover mechanisms enhance transmission reliability and resilience to link failures and packet loss. These capabilities provide differentiated and predictable network services for upper-layer agent interactions.

\textit{2) Agent connectivity layer.} This layer serves as the unified access and forwarding interface between heterogeneous agents and the underlying network. AXG provide agent access, protocol adaptation and conversion based on intermediate representations (IRs), capability proxying, semantic addressing, and message forwarding across heterogeneous devices, protocols, and communication interfaces. In addition, AXG perform identity authentication and security checks at access points and maintain synchronization with the AXP regarding agent identifiers, capability descriptions, operational states, and service interface information. By abstracting protocol-specific and platform-specific differences, this layer enables heterogeneous agents to access the exchange infrastructure through a unified interface.

\textit{3) Agent network management and control layer.} This layer constitutes the control and orchestration core of AXN and is primarily implemented by the AXP. It comprises an agent registration and resolution center and an agent collaboration management platform. The former maintains agent identities, capability descriptions, operational states, and service endpoint mappings, providing the foundation for unified registration, semantic resolution, and dynamic discovery. The latter is responsible for task decomposition, capability matching, collaborative orchestration, cross-domain resource scheduling, operational monitoring, and policy optimization according to application requirements and network conditions. Through the coordination of these two functional entities, the layer enables unified agent management, adaptive service orchestration, and closed-loop operational control.

\textit{4) Agent application layer.} As the service-facing layer, this layer supports application scenarios such as industrial manufacturing, intelligent transportation, the low-altitude economy, smart logistics, and smart cities. Through capability orchestration interfaces, applications can dynamically discover, select, and compose heterogeneous agents to accomplish cross-platform and cross-domain tasks. By exposing unified service interfaces and abstracting differences in underlying agent protocols and network infrastructures, this layer simplifies application development and facilitates the deployment of collaborative agent services across distributed environments.

\subsection{Operational Workflow}

\begin{figure}[!t]
\centering
\includegraphics[width=\columnwidth,height=0.62\textheight,keepaspectratio]{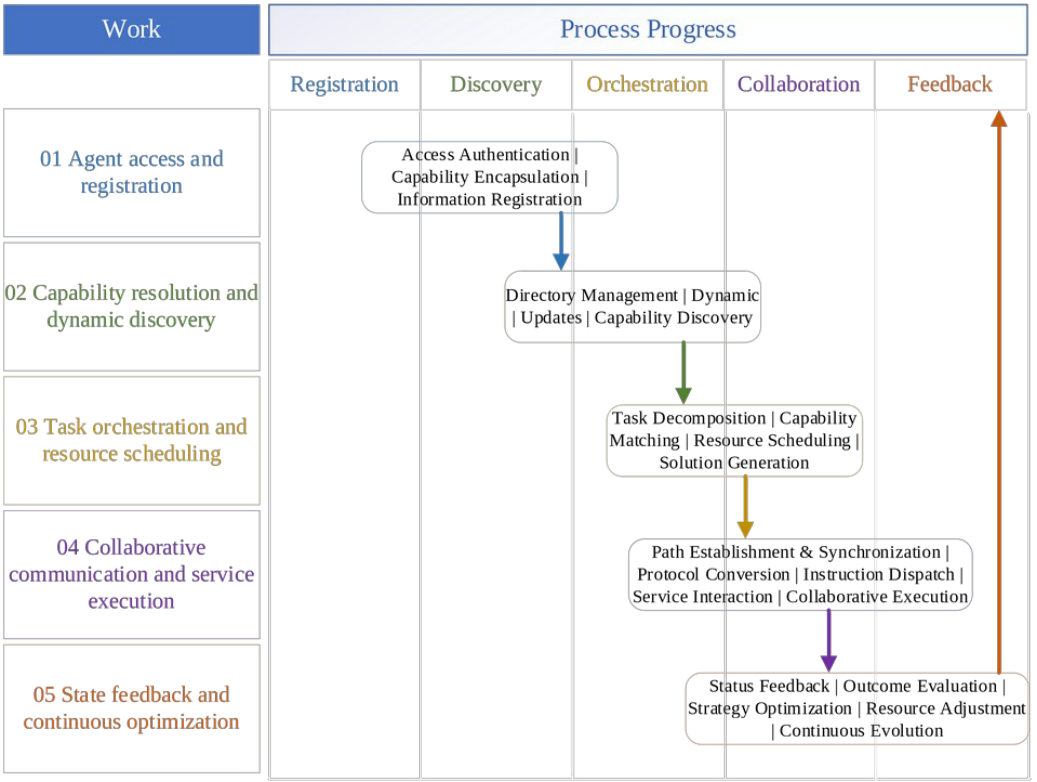}
\caption{Closed-loop workflow for autonomous agent operation}
\label{fig:3}
\end{figure}

The layered architecture defines the functional responsibilities of AXN, while the operational workflow illustrates how these functions interact to support end-to-end agent collaboration. As shown in Fig.~\ref{fig:3}, AXN operates through a five-stage closed-loop workflow comprising agent access and registration, capability resolution and dynamic discovery, task orchestration and resource scheduling, collaborative communication and service execution, and state feedback and continuous optimization. Through the coordinated operation of the AXP, AXG, and the underlying deterministic network, this workflow enables dynamic agent collaboration and adaptive network resource management.

\textit{1) Agent Access and Registration.} Heterogeneous agents, including robots, unmanned aerial vehicles (UAVs), intelligent connected vehicles, and AI assistants, first connect to AXN through AXG. Upon access, an AXG performs identity authentication and security checks, extracts and encapsulates agent-specific protocol and capability information, and forwards the registration request to the AXP. The request contains essential metadata, including the agent identifier, capability descriptions, service endpoints, operational states, and security attributes. Upon receiving the request, the agent registration and resolution center validates the registration information and establishes a unified record associating the agent's identity with its capabilities and service endpoints, providing the foundation for subsequent discovery and invocation.

\textit{2) Capability Resolution and Dynamic Discovery.} Following registration, the AXP maintains a dynamic capability directory and updates agent records as agents join, leave, migrate, change capabilities, or become unavailable. When an application requests a specific capability, the AXP performs identifier resolution and semantic capability discovery to identify suitable candidate agents. The discovery process considers multiple dimensions, including capability type, deployment location, resource availability, operational state, and trust level, thereby enabling accurate matching between service requirements and available agents.

\textit{3) Task Orchestration and Resource Scheduling.} When a user or application submits a collaborative task, the AXP interprets its intent and derives the associated functional, operational, security, and network QoS requirements. Based on these requirements, the task is decomposed into subtasks, and candidate agents are selected through joint evaluation of capability matching, resource availability, network conditions, execution priority, and security constraints. The AXP subsequently generates a coordinated execution plan, including task assignments, execution dependencies and sequences, and corresponding computing and network resource scheduling policies, establishing the basis for collaborative execution.

\textit{4) Collaborative Communication and Service Execution.} Based on the orchestration results, the AXP translates application-level QoS requirements into enforceable network policies and resource configurations and distributes them to the relevant network control entities and AXG. The underlying deterministic network establishes end-to-end transport paths according to the specified QoS constraints, while AXG perform protocol conversion, semantic addressing, and message forwarding across heterogeneous agent environments. The selected agents then exchange task-related information and execute their assigned subtasks according to the orchestration plan, enabling coordinated service delivery across domains.

\textit{5) State Feedback and Continuous Optimization.} During task execution, agents and the underlying network continuously report operational information to the AXP, including task progress, resource utilization, and network QoS metrics. The AXP evaluates the collected feedback against the expected service requirements and execution objectives. When node failures, capability changes, resource contention, or network degradation are detected, the AXP dynamically adjusts the orchestration plan by reselecting agents, reallocating resources, migrating tasks, or modifying network paths and transport policies. The resulting adjustments are fed back into the execution process, completing the closed-loop optimization and enabling adaptive operation under dynamic conditions.

\subsection{Comparison With Related Paradigms}

Research on the Internet of Agents (IoA) and agent-enabled networking has evolved from basic capability discovery and agent collaboration toward heterogeneous protocol interoperability, network capability integration, and cross-domain resource optimization. However, existing paradigms differ in their architectural scopes, technical objectives, and levels of collaborative control. Given these differences, Table~\ref{tab:1} provides a functional comparison of AXN with five representative paradigms, namely IoA \cite{ref01}, AONP \cite{ref21}, ACN \cite{ref29}, OSAF \cite{ref32}, and BiPlane \cite{ref33}, across six dimensions: research objectives, primary technical focus, registration and discovery mechanisms, gateway-based access, collaborative orchestration, and closed-loop control.

From the perspective of agent interconnection and collaboration, IoA, AONP, and ACN represent three complementary approaches to open agent collaboration, protocol-level interoperability, and agent--network integration, respectively. IoA targets large-scale interconnection among heterogeneous agents in open environments. It integrates capability publication and discovery, dynamic task matching, collaboration negotiation, and conflict resolution to facilitate interoperability and coordinated execution across distributed agents. AONP develops an open protocol suite for IoA, comprising AIDP, SRMP, M2TP, and SMIP, which collectively support cross-domain discovery, semantic routing, multimodal communication, and session management. Its gateway architecture further enables authentication, authorization, message proxying, and distributed forwarding. In contrast, ACN is oriented toward the evolution of 6G networks and investigates the integration of agent management with network capabilities. Through automated registration and discovery, task negotiation, and network function coordination, it explores bidirectional enhancement between agent services and communication networks. These paradigms establish important foundations for agent interconnection and network integration, but their architectural priorities differ from those of AXN. By coordinating the AXP and AXG, AXN integrates unified identity registration, semantic capability discovery, heterogeneous protocol adaptation, task orchestration, and network resource scheduling within a common exchange infrastructure. In particular, it explicitly connects agent-level task requirements with underlying network capabilities and transport resources, enabling coordinated management across the application and network layers.

\begin{table*}[!t]
\caption{COMPARISON OF AXN WITH RELATED PARADIGMS}
\label{tab:1}
\centering
\footnotesize
\setlength{\tabcolsep}{3pt}
\renewcommand{\arraystretch}{1.18}
\begin{tabularx}{\textwidth}{>{\raggedright\arraybackslash}p{0.075\textwidth}*{6}{>{\raggedright\arraybackslash}X}}
\toprule
\textbf{Paradigm} & \textbf{Objective} & \textbf{Focus} & \textbf{Registration and discovery} & \textbf{Gateway access} & \textbf{Collaborative orchestration} & \textbf{Closed-loop control} \\
\midrule
AXN & Heterogeneous agent interconnection and joint computing--network coordination & Identity and capability abstraction; semantic addressing; deterministic transport & Unified identifiers and capability descriptions; semantic discovery and dynamic matching & AXG: heterogeneous access, protocol adaptation, message forwarding & AXP: joint scheduling based on task intent, capability, and network QoS & Adjusts tasks, paths, and resources based on agent states, progress, and network QoS \\
IoA\cite{ref01} & Large-scale heterogeneous agent interconnection and collaboration & Capability discovery, task matching, negotiation, conflict resolution & Capability publication, notification, and dynamic discovery & Heterogeneous agent and protocol interoperability & Dynamic task matching, negotiation, collaboration & Consensus and conflict resolution using collaboration feedback \\
AONP\cite{ref21} & Open IoA protocol suite & Semantic routing, multimodal transport, session and authorization management & AIDP: cross-domain discovery, resolution, and address mapping & AGW: registration, authentication, authorization, proxying, distributed forwarding & SRMP, M2TP, SMIP: routing, transport, and session management & Interaction via intent interpretation, messaging, session and security management \\
ACN\cite{ref29} & Mutual enhancement of agents and 6G networks & Agent management, network capability exposure, computing--communication integration & Automatic registration, discovery announcements, permission management, disaster recovery & Agent runtime management and access to 6G network capabilities & Task management, collaboration negotiation, intelligent matching & Functional coordination via agent management, task collaboration, and network control \\
OSAF\cite{ref32} & Cross-domain coordination and QoS assurance for large-scale deterministic networks & Cross-domain routing and scheduling; latency priority; deterministic transport & Not a primary focus & Heterogeneous network-domain interconnection and deterministic transport & Joint routing and scheduling using cross-domain coordination and T-DRL & Optimizes routing and scheduling using service demands and network states; evaluates QoS \\
BiPlane\cite{ref33} & Efficient LLM-training network interconnection & Traffic behavior awareness, cross-layer interconnect, transport coordination & Not a primary focus; traffic classification & Connection-oriented and connectionless networks jointly carry training traffic & Traffic-aware path selection and DAPO-based forwarding optimization & Adapts policies to traffic and network states using performance feedback \\
\bottomrule
\end{tabularx}
\end{table*}

From the perspective of network transport and resource optimization, OSAF and BiPlane primarily address transmission performance and resource scheduling in specific networking environments. OSAF targets large-scale heterogeneous deterministic networks and jointly optimizes routing and scheduling through cross-domain coordination and reinforcement learning to satisfy end-to-end QoS requirements, particularly latency constraints. BiPlane addresses the communication requirements of distributed large language model (LLM) training under periodic and bursty traffic patterns. By combining connection-oriented and connectionless networking within a cross-layer interconnect architecture, it improves transmission efficiency through traffic-aware resource management and policy optimization. These approaches contribute valuable mechanisms for deterministic transport, cross-domain network coordination, and traffic-aware resource optimization. Nevertheless, their primary objectives lie in network-level transmission and resource optimization, rather than the unified management of agent identities, semantic capability discovery, and task-level collaborative orchestration. AXN complements these mechanisms by translating agent capabilities, task intents, and application-level QoS requirements into coordinated network resource requirements, thereby enabling deterministic transport capabilities to support dynamic, cross-domain agent collaboration.

Compared with these related paradigms, AXN offers three distinguishing capabilities, i.e., a unified exchange architecture, joint agent and network orchestration, and cross-layer closed-loop coordination. First, the coordinated AXP-AXG architecture integrates unified identification, semantic capability discovery, heterogeneous protocol adaptation, and message forwarding into a common exchange infrastructure, enabling unified access and capability exchange across heterogeneous platforms. Second, intent-driven orchestration jointly considers agent capabilities, operational states, task constraints, and network QoS requirements, establishing coordinated decision-making from agent selection and task assignment to computing and network resource scheduling. Third, AXN establishes a cross-layer closed loop spanning agent registration and discovery, task orchestration, collaborative execution, and state feedback. By continuously incorporating changes in task progress, agent availability, resource utilization, and network performance, the AXP dynamically adjusts agent collaboration relationships, task assignments, and network resource configurations. Rather than replacing existing agent protocols or network optimization mechanisms, AXN provides a unified exchange and cross-layer coordination framework that integrates and complements their respective capabilities, offering a systematic approach to large-scale cross-domain agent interconnection, collaborative task execution, and deterministic service assurance.

%% file: sections/04_key_mechanisms.tex
\section{KEY MECHANISMS OF AXN}

\label{sec:04_key_mechanisms}

Open access, capability exchange, and cross-domain collaboration require AXN to extend beyond conventional connectivity and data transport toward unified identity and capability management, collaborative orchestration, joint computing and network resource scheduling, protocol interoperability, and trust and security assurance. Unlike conventional networks centered on endpoints and data flows, agent interconnection involves evolving capabilities, dynamic task dependencies, complex interaction semantics, and diverse QoS requirements. This section examines the requirements, limitations of existing approaches, and potential research directions across five enabling technical areas.

\subsection{Automated registration and discovery}

Automated registration and discovery form the foundation of large-scale agent interconnection in open environments. Unlike conventional endpoints and service instances, agents are characterized not only by identities and network addresses but also by multidimensional capabilities, including domain knowledge, reasoning and planning, tool invocation, task execution, and collaborative interaction. Their operational states and deployment locations may also change dynamically. AXN therefore requires unified identity and capability representations to support registration, capability publication, state updates, semantic retrieval, and cross-domain discovery, enabling task initiators to identify suitable agents or combinations of agents.

Conventional Domain Name System (DNS) and microservice discovery mechanisms primarily map names to addresses or service instances, with limited support for agent capabilities and collaborative semantics. The IoA architecture proposed in \cite{ref01} integrates registration, capability publication, task discovery, and collaborative execution, extending conventional service discovery toward agent identity and capability management. Nevertheless, heterogeneous identity schemes, capability descriptions, and service interfaces hinder cross-domain identity recognition and semantic matching. Growing agent populations and frequent state changes further increase directory maintenance and retrieval overhead. The challenge is to balance identity trustworthiness, semantic interoperability, and discovery scalability.

A promising approach is to associate agent identities with capabilities, service endpoints, operational states, and security attributes through unified identifiers, structured capability schemas, and semantic ontologies. Knowledge graphs, semantic vector retrieval, and retrieval-augmented techniques could extend conventional keyword- and address-based matching toward task-intent and capability-oriented discovery. Candidate agent combinations could be recommended based on historical collaboration relationships, resource loads, and QoS information. Hierarchical distributed directories, cross-domain capability indexes, and adaptive cache updates could further balance discovery accuracy, latency, and scalability.

LLM-based capability parsing, intent understanding, and semantic matching may also suffer from timeouts and hallucinations. Timeout controls, bounded retries, and structured-output validation could mitigate these risks, with registered capability records and authorization constraints serving as verification references. When model invocation fails or generated outputs violate constraints, rule-based matching, attribute-based filtering, or semantic vector retrieval could provide fallback mechanisms, preventing unreliable results from propagating into subsequent orchestration.

\subsection{Collaborative orchestration}

Once relevant capabilities have been discovered, heterogeneous agents must be dynamically organized to accomplish complex tasks under specified service constraints. Unlike conventional service orchestration based on predefined workflows, agent collaboration involves dynamic task decomposition, role assignment, collaboration adjustment, and iterative feedback. AXN therefore needs to support task-intent understanding, capability matching, collaborative workflow construction, execution monitoring, and dynamic reorchestration while coordinating computing and network resources.

Existing multi-agent orchestration mechanisms based on static workflows or predefined roles \cite{ref34}, \cite{ref35} support collaboration within constrained environments but face limitations in open, cross-domain scenarios. Evolving task dependencies and execution conditions may render fixed workflows inadequate, while changes in agent capabilities, resource loads, and network states can invalidate task assignments. Heterogeneous capability descriptions, communication protocols, and security policies further complicate task coordination and failure recovery.

To address these challenges, multilayer graph representations comprising task graphs, collaboration graphs, and execution graphs could capture task dependencies, inter-agent relationships, and execution states, respectively, providing a consistent basis for planning and execution. LLM-based intent understanding and task decomposition could be integrated with constraint solving and graph optimization to identify candidate agents, assign roles, and construct executable workflows. State monitoring, local replanning, and agent replacement could accommodate node failures, capability changes, and evolving task requirements. LLM-generated plans should also be validated against task dependencies and resource constraints, with local replanning or predefined workflows serving as fallback mechanisms.

Beyond reactive adaptation, multi-agent reinforcement learning (MARL) could be investigated within the collaborative orchestration module of the AXP. Task progress, agent resource loads, and network QoS states could constitute the state space; task assignments, agent-instance selection, and collaboration adjustments could form the action space; and the reward function could incorporate task completion rates, execution latency, resource overhead, and penalties for QoS violations. This formulation could enable adaptive optimization of cross-domain collaboration policies, although detailed algorithm design, convergence analysis, and experimental validation remain open research topics.

\subsection{Cross-domain scheduling}

While collaborative orchestration determines task requirements and agent organization, cross-domain scheduling maps these decisions to available computing and network resources. Agents distributed across cloud computing centers, edge nodes, enterprise campuses, and administrative domains may provide equivalent capabilities through instances with different computing capacities, network locations, and operational states. AXN must therefore jointly select service instances and transmission paths by considering capability compatibility, resource availability, network latency, bandwidth, and reliability, enabling differentiated QoS assurance for heterogeneous tasks.

Conventional IP routing primarily relies on network topology and reachability, with limited awareness of task semantics, agent capabilities, and computing resource states. Although computing-aware routing \cite{ref28} and deterministic networking provide foundations for joint computing and network optimization, agent-oriented scheduling still faces challenges in semantic-to-network requirement mapping, cross-domain resource visibility, and multi-objective optimization. Moreover, task control, tool invocation, and bulk data exchange impose different latency, bandwidth, and reliability requirements, making a single path-selection policy insufficient to balance task performance, resource efficiency, and service cost.

A potential framework could integrate task-intent interpretation, computing and network state awareness, coordinated path selection, and QoS feedback. Semantic addressing could map task requirements to agent service identifiers and candidate instances. Network-state information collected through controllers and telemetry, combined with SRv6-based path programmability, agent capabilities, computing loads, and resource costs, could inform joint scheduling decisions. Multi-objective optimization could minimize task completion latency and service costs while improving resource utilization, subject to capability, bandwidth, and reliability constraints. Constraint filtering, hierarchical ranking, and candidate pruning could further reduce scheduling overhead.

For latency and reliability sensitive services, such as industrial control, latency bounds, jitter tolerance, and reliability requirements should be mapped to explicit path and resource constraints. Resource reservation, deterministic queue scheduling, explicit path control, redundant paths, and fast failover could limit delay variation and improve service continuity. Further research on cross-domain state sharing, distributed decision-making, and dynamic rescheduling is needed to strengthen coordination between agent orchestration and underlying resource allocation.

\subsection{Heterogeneous protocol conversion}

Cross-domain scheduling presupposes interoperability among selected agents. MCP primarily standardizes interactions with external tools and resources, whereas A2A supports inter-agent task collaboration. Different platforms may also adopt distinct message formats, task-state representations, and authentication mechanisms. For example, an A2A agent invoking an MCP-exposed tool generally requires protocol adaptation and service encapsulation, while exposing agent capabilities to MCP clients may require wrapping callable functions as MCP tools. Without unified conversion mechanisms, cross-protocol interactions incur repeated interface development, limited capability reuse, and inconsistent task states. Duan et al. \cite{ref29} identify protocol conversion as an important approach to overcoming heterogeneous protocol barriers. AXN therefore requires unified multiprotocol access and semantic conversion that preserve task semantics, interaction states, and security attributes.

Conventional protocol gateways rely primarily on field mapping, format conversion, and message encapsulation. Although these mechanisms address structural differences, they provide limited support for high-level semantics, including task objectives, capability constraints, tool invocations, and long-running execution states. Incompatible interaction paradigms and state-transition mechanisms may further cause semantic loss, inconsistent task states, or authorization violations. Frequent conversion also increases development and maintenance overhead as protocols proliferate. Balancing conversion efficiency, semantic consistency, and adaptability remains challenging.

A promising approach is a protocol-independent intermediate representation (PIIR) that abstracts identities, tasks, capabilities, contexts, execution states, and security attributes into a common semantic structure from which target-protocol messages can be reconstructed. This model reduces conversion complexity, i.e., for $N$ protocols, direct pairwise conversion may require up to $N(N-1)$ directed converters, whereas a hub-based architecture requires only $2N$ input and output adapters in total.

Building on PIIR, protocol knowledge graphs, semantic matching, and LLM-assisted parsing could facilitate the automatic alignment of protocol concepts, message fields, and interaction states. Runtime state monitoring, semantic consistency validation, and exception recovery could mitigate task-intent deviation and context loss. Future research should investigate standardized intermediate representations, formal modeling of interaction states, and automated consistency verification to improve interoperability and adaptability in open agent ecosystems.

\subsection{Trust and security assurance}

The preceding mechanisms enable cross-domain capability discovery, orchestration, and invocation, but their operation depends on a corresponding trust and security framework. Unlike conventional endpoints, autonomous agents can plan tasks, invoke tools, and collaborate with other entities, extending security requirements beyond connectivity and data access to task execution and collaborative behavior. AXN must therefore support identity authentication, fine-grained authorization, capability invocation control, collaboration monitoring, dynamic risk assessment, and incident traceability to mitigate identity spoofing, prompt injection, tool hijacking, privacy leakage, and malicious collaboration \cite{ref16}.

Conventional security mechanisms based on static authentication and access control lists primarily govern admission and resource access, making them insufficient for dynamic agent capabilities and collaboration relationships. Autonomous tool selection and agent invocation make predefined permissions difficult to apply to all interactions, while malicious instructions and untrusted content may propagate across agents, leading to privilege abuse, unauthorized invocation, or unintended collaboration. Differences in identity systems, trust models, and auditing policies further complicate cross-domain authentication and coordinated security response.

A potential solution is to integrate unified digital identities, zero-trust access control, and dynamic risk assessment into a common security framework. Decentralized identifier (DID), digital certificates, and cross-domain trust mapping could facilitate verifiable authentication and trusted access. Fine-grained authorization based on task context, capability types, and risk levels could regulate agent behavior, with continuous verification applied to high-risk tool invocations and sensitive data access. Agent behavior logs, tool invocation records, and network communication information could support anomalous collaboration detection, cross-domain risk correlation, and automated incident response. Finally, verifiable execution logs, trusted auditing, and execution provenance could enhance the transparency, traceability, and accountability of cross-domain collaboration.

%% file: sections/05_experimental_evaluation.tex
\section{EXPERIMENTAL EVALUATION}

\label{sec:05_experimental_evaluation}

\subsection{Prototype Construction}

To evaluate the feasibility of the proposed architecture, an AXN prototype was designed and implemented, comprising the AXP, AXG, test agents, and a deterministic transport network provided by the CENI infrastructure. The AXP manages agent registration and capability information, semantic indexing, candidate service instance scheduling, and forwarding policy generation. AXG provide heterogeneous protocol adaptation for MCP, A2A, and ANP, together with request parsing, semantic addressing, message forwarding, and security filtering. Based on the dynamic Agent Forwarding Table (AFT) distributed by the AXP, AXG perform service instance lookup and forward requests across domains according to the scheduling policies. The prototype enables interconnection and collaborative task execution among heterogeneous agents and is evaluated across five functional areas.

\textit{1) Agent Registration Verification.} The registration and capability management modules are evaluated in terms of registration and deregistration correctness and response latency, validating the basic functionality of unified agent management.

\textit{2) Semantic Addressing Verification.} Tests with different numbers of registered agents evaluate the correctness and response latency of task-intent interpretation, capability matching, and service instance localization, assessing the scalability of semantic addressing and its support for subsequent task assignment and collaborator selection.

\textit{3) Cross-Domain Addressing and Scheduling Verification.} The prototype integrates semantic addressing, AFT-based candidate instance mapping, and multi-factor weighted selection to evaluate cross-domain addressing performance and task execution latency under different scheduling weight configurations.

\textit{4) Multiprotocol Conversion Verification.} An A2A client invoking a weather tool exposed through MCP is used as a representative case to evaluate request parsing, protocol adaptation, response delivery, and reverse protocol encapsulation.

\textit{5) Gateway Data Protection Verification.} Sensitive information detection and masking mechanisms deployed at AXG are tested to evaluate their basic data protection capabilities during cross-domain message forwarding.

\begin{figure}[!t]
\centering
\includegraphics[width=\columnwidth,height=0.62\textheight,keepaspectratio]{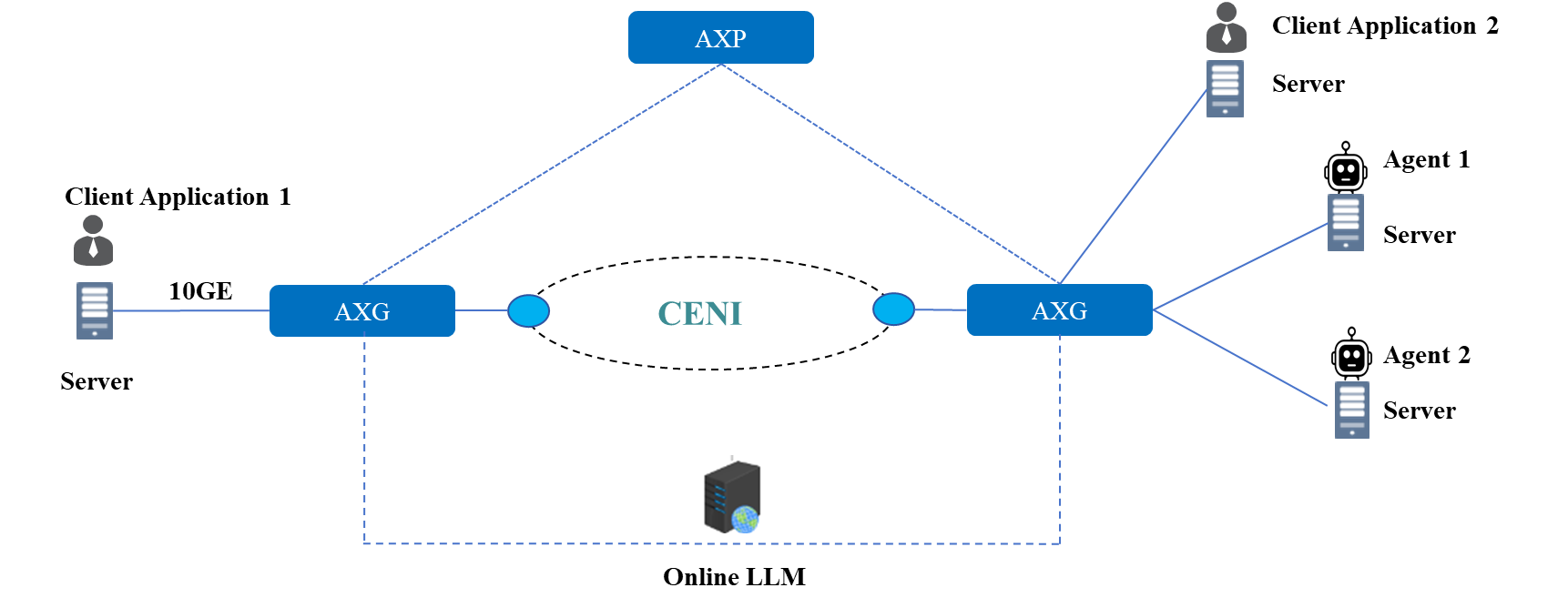}
\caption{Environment Topology}
\label{fig:4}
\end{figure}

As illustrated in Fig.~\ref{fig:4}, clients and agents connect to AXG through 10 Gbit/s links. Two laboratories in Nanjing are interconnected through an approximately 4,000 km cross-domain deterministic network path provided by CENI, traversing Nanjing-Wuhan-Guiyang-Wuhan-Nanjing. This tested supports the evaluation of agent registration, semantic addressing, cross-domain scheduling, multiprotocol conversion, and gateway data protection. The current experiments primarily assess agent exchange functionality and application-level scheduling performance. The underlying network delay bounds, jitter, packet loss rate, and failure recovery capabilities have not yet been independently evaluated. Therefore, the effectiveness of end-to-end deterministic QoS assurance remains to be verified through further network experiments.

\subsection{Agent Registration Verification}

To evaluate registration management performance, 500 registration requests and 500 deregistration requests were issued. Two metrics were considered, i.e., request success rate and response latency. Response latency was measured from the transmission of an HTTP request to the receipt of its corresponding response. An operation was considered successful upon receipt of a successful HTTP response. The success rate for each operation was calculated as the ratio of successfully completed requests to the total number of corresponding requests. The results are presented in Table~\ref{tab:2}.

\begin{table}[!t]
\caption{REGISTRATION AND DEREGISTRATION PERFORMANCE}
\label{tab:2}
\centering
\footnotesize
\setlength{\tabcolsep}{3pt}
\renewcommand{\arraystretch}{1.18}
\begin{tabularx}{\columnwidth}{>{\raggedright\arraybackslash}Xcc}
\toprule
\textbf{Metric} & \textbf{Registration} & \textbf{Deregistration} \\
\midrule
Successful / total requests & 500/500 & 500/500 \\
Mean latency (ms) & 226.22 & 99.34 \\
Minimum latency (ms) & 141.32 & 56.61 \\
P50 latency (ms) & 198.86 & 99.60 \\
P95 latency (ms) & 337.06 & 123.05 \\
P99 latency (ms) & 937.34 & 140.39 \\
Maximum latency (ms) & 1286.95 & 301.54 \\
Total completion time (s) & \multicolumn{2}{c}{162.83 (1,000 requests)} \\
\bottomrule
\end{tabularx}
\end{table}

Both registration and deregistration achieved a 100\% success rate. The average registration latency was 226.22 ms, approximately 2.3 times that of deregistration (99.34 ms). This difference is primarily attributable to the additional processing involved in registration, including database writes and associated lock management, capability vector storage, and cross-domain list synchronization. In contrast, deregistration mainly involves resource release and state updates. The latency distributions also exhibit distinct characteristics. Deregistration shows a relatively concentrated distribution, with only a small gap between the 50th and 99th percentiles (P50 and P99). Registration exhibits a more pronounced long tail, with P50 and P99 reaching 198.86 ms and 937.34 ms, respectively, while the maximum latency exceeds 1.2 s. This indicates that a small proportion of registration requests experience substantially longer processing times, potentially due to database lock contention or limited gateway processing concurrency under consecutive registration requests. Future optimization will therefore focus on reducing registration tail latency and improving the efficiency of concurrent request processing.

\subsection{Semantic Addressing Verification}

Following the evaluation of agent registration, semantic addressing experiments were conducted to assess AXN capabilities in task-intent interpretation, capability matching, and service localization. Three configurations with 10, 100, and 1,000 registered agents were evaluated. Each configuration employed ten concurrent threads, each issuing 100 distinct collaborative requests, yielding 1,000 requests per configuration. The semantic addressing success rate was defined as the proportion of requests for which the recommended agent or tool matched the expected target. Response latency was measured from request issuance to receipt of the corresponding recommendation. The results are presented in Table~\ref{tab:3}.

All three configurations achieved a 100\% success rate, with total completion times of 184.82, 185.45, and 199.12 s, respectively. As the registered agent population increased from 10 to 100, the average latency increased marginally from 149.18 to 150.14 ms, while P50, P95, P99, and total completion time remained nearly unchanged. A further increase to 1,000 agents raised the average latency by 22.2\%, from 150.14 to 183.42 ms, and P50 by 27.3\%, from 152.80 to 194.44 ms. Nevertheless, the total completion time increased by only 7.4\%, from 185.45 to 199.12 s. Across a huge increase in the registered agent population, the average latency increased by less than 25\%, suggesting favorable scalability within the evaluated range.

The latency distributions further characterize addressing performance. Across all configurations, the minimum latency remained between 88.23 and 88.68 ms, indicating a stable lower-end response latency under favorable request conditions. With 1,000 registered agents, P50, P95, and P99 were 194.44, 200.76, and 201.72 ms, respectively, with a maximum latency of 203.18 ms. The gap between P50 and P99 was only 7.28 ms, while the maximum exceeded P99 by 1.46 ms, indicating a concentrated latency distribution without pronounced tail latency under the tested workload. Overall, AXN extends conventional address-based forwarding toward task-semantic service localization, achieving reliable semantic addressing with response latencies of approximately 200 ms at the evaluated scale of 1,000 registered agents.

\begin{table}[!t]
\caption{SEMANTIC ADDRESSING PERFORMANCE}
\label{tab:3}
\centering
\footnotesize
\setlength{\tabcolsep}{3pt}
\renewcommand{\arraystretch}{1.18}
\begin{tabularx}{\columnwidth}{>{\raggedright\arraybackslash}Xccc}
\toprule
\textbf{Metric} & \textbf{10 agents} & \textbf{100 agents} & \textbf{1,000 agents} \\
\midrule
Successful / total requests & 1000/1000 & 1000/1000 & 1000/1000 \\
Mean latency (ms) & 149.18 & 150.14 & 183.42 \\
Minimum latency (ms) & 88.23 & 88.43 & 88.68 \\
P50 latency (ms) & 150.28 & 152.80 & 194.44 \\
P95 latency (ms) & 181.18 & 181.32 & 200.76 \\
P99 latency (ms) & 185.23 & 185.05 & 201.72 \\
Maximum latency (ms) & 186.23 & 188.70 & 203.18 \\
Total completion time (s) & 184.82 & 185.45 & 199.12 \\
\bottomrule
\end{tabularx}
\end{table}

\subsection{Cross-Domain Addressing and Scheduling Verification}

Semantic addressing identifies a target service, but multiple geographically distributed instances may provide the same capability. To support cross-domain instance selection, the prototype adopts a hierarchical mapping mechanism linking service identifiers, instance addresses, and network paths. Based on agent registration and service list synchronization, the AXP assigns a common IPv6 anycast identifier, termed the Address Space Identifier (ASID), to instances providing the same service. Each instance is associated with a unique unicast address and a Backend Identifier (BID), establishing a mapping. When an instance joins, leaves, or changes state, the AXP updates the mapping and synchronizes the changes with the dynamic Agent Forwarding Table (AFT) maintained by AXG. Once semantic addressing resolves a request to an ASID, the AXG retrieves candidate BIDs from the AFT and selects an instance based on service capabilities, network conditions, and resource costs. The selected instance unicast address is then associated with a reachable network path for cross-domain forwarding. Changes in instance availability or network reachability are handled through dynamic AFT updates and forwarding target adjustments.

The prototype employs weighted scalarization for multi-objective instance selection. The scheduling objective is formulated as

\begin{equation}
\label{eq:scheduling_objective}
\begin{aligned}
\min F(x) &= \sum_{i=1}^{n} \omega_i f_i(x) \\
\text{s.t.}\quad &\sum_{i=1}^{n}\omega_i=1,\quad \omega_i\geq 0
\end{aligned}
\end{equation}

Let $c$ denote the feasible set of candidate instances, $x$ denote a candidate instance, $f_i(x)$ denote the normalized cost of the $i$-th metric within [0, 1], and $\omega_i$ denote corresponding nonnegative weight. 

\begin{table*}[!h]
\caption{SERVICE AND NETWORK PARAMETERS}
\label{tab:4}
\centering
\footnotesize
\setlength{\tabcolsep}{3pt}
\renewcommand{\arraystretch}{1.18}
\begin{tabularx}{\textwidth}{>{\hsize=1.6\hsize\raggedright\arraybackslash}X
    *{4}{>{\hsize=0.85\hsize\centering\arraybackslash}X}}
\toprule
\textbf{Agent} & 
\textbf{\shortstack{Service\\success rate}} & 
\textbf{\shortstack{Mean cost per\\invocation (USD)}} & 
\textbf{\shortstack{Mean processing\\time (ms)}} & 
\textbf{\shortstack{Mean gateway-to-\\agent RTT (ms)}} \\
\midrule
Report generation agent 1 
& 100\% & 0.002933 & 59.330 & 53.988 \\
Report generation agent 2 
& 100\% & 0.008509 & 99.100 & 53.983 \\
Manuscript refinement agent 1 
& 100\% & 0.013814 & 254.990 & 56.752 \\
Manuscript refinement agent 2 
& 100\% & 0.003848 & 98.620 & 54.007 \\
\bottomrule
\end{tabularx}
\end{table*}

Meanwhile,four factors are considered, including service success rate, average service cost, average processing time, and average network round-trip time (RTT). The success rate is converted into a failure-risk cost, while the other metrics are normalized to ensure a consistent minimization direction. The weights can be estimated from historical data or configured according to service priorities, allowing the scheduling policy to adapt to different application requirements.

For experimental evaluation, client application 1 issues 360 research report generation tasks, each comprising two sequential stages. First, a report generation agent decomposes the topic into subtopics, generates an outline, and drafts the report. A manuscript refinement agent then improves the generated content. Four agent nodes powered by heterogeneous LLMs are deployed on the testbed, including two report generation agents and two manuscript refinement agents. Through active probing and state synchronization, AXG monitor service success rate, average invocation cost, average processing time, and average gateway-to-agent network RTT for cross-domain instances. The measured values are reported in Table~\ref{tab:4}.

Two controlled experiments are conducted using the same task set. The first adopts an equal-weight policy, assigning 0.25 to each of the four metrics. The second prioritizes latency by increasing the weights of average processing time and network RTT to 0.4 each, while reducing the weights of service success rate and service cost to 0.1 each. End-to-end task latency is measured from task initiation to receipt of the final completion response. The corresponding mean latencies are reported in Table~\ref{tab:5}.

\begin{table}[!h]
\caption{END-TO-END LATENCY PERFORMANCE}
\label{tab:5}
\centering
\footnotesize
\setlength{\tabcolsep}{3pt}
\renewcommand{\arraystretch}{1.18}
\begin{tabularx}{\columnwidth}{>{\raggedright\arraybackslash}Xc}
\toprule
\textbf{Scheduling policy} & \textbf{\shortstack{Mean task\\latency (ms)}} \\
\midrule
Equal objective weights & 233.45 \\
Increased latency-related weights & 167.81 \\
\bottomrule
\end{tabularx}
\end{table}

Under equal weighting, the average end-to-end latency is 233.45 ms. Prioritizing latency-related factors shifts instance selection toward agents with lower processing times and network RTTs, reducing the mean latency to 167.81 ms, a 28.1\% improvement. These results demonstrate that, under the evaluated workload, adjusting multi-objective scheduling weights enables AXG to select more latency-efficient service instances across heterogeneous domains. The experiment provides empirical evidence of capability to perform adaptive cross-domain instance selection, which in differentiated service priorities.

\subsection{Multiprotocol Conversion Verification}

\begin{figure}[!h]
\centering
\includegraphics[width=\columnwidth,height=0.62\textheight,keepaspectratio]{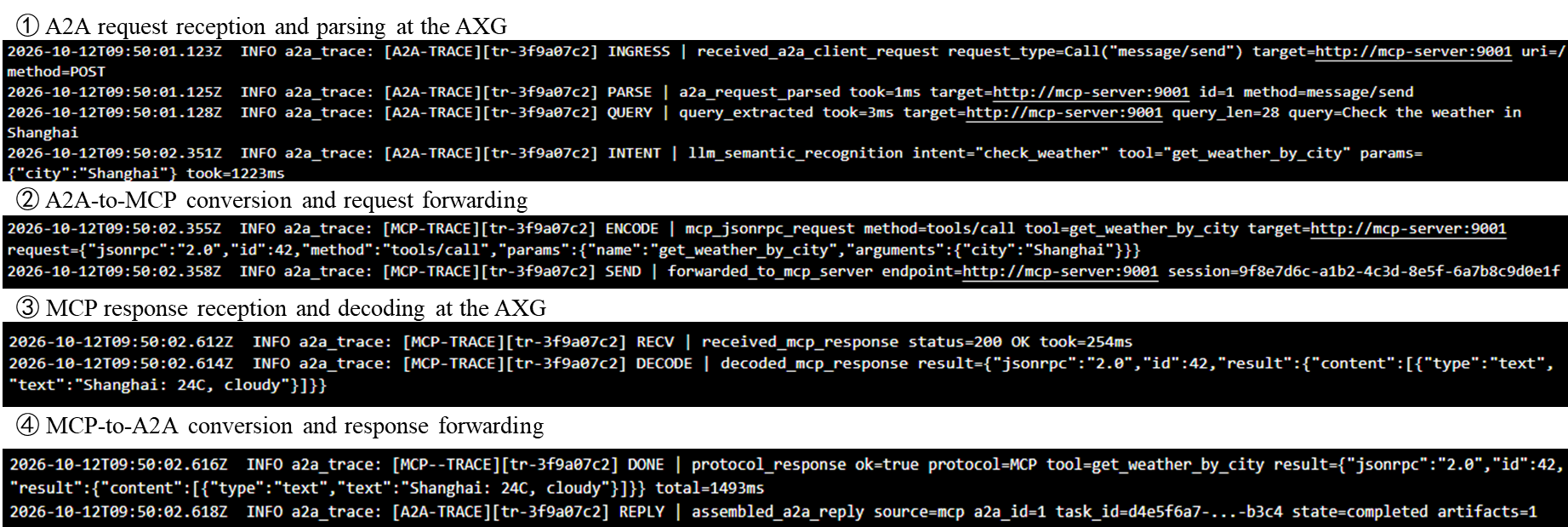}
\caption{Interaction process}
\label{fig:5}
\end{figure}

Beyond cross-domain instance selection, effective agent collaboration requires interoperability across heterogeneous protocols. To evaluate protocol conversion capabilities, an A2A client (Application 1) invokes a weather query tool exposed by an MCP server through an AXG. Fig.~\ref{fig:5} illustrates the gateway interaction process.

The bidirectional conversion comprises four stages. First, the AXG parses the incoming A2A request, extracts the task intent (``Check the weather in Shanghai''), and identifies the target tool (get\_weather\_by\_city) and its corresponding argument (city: Shanghai) through semantic matching. Second, the AXG translates the A2A request into an MCP-compatible tool invocation, encodes it according to the JSON-RPC 2.0 message format adopted by MCP, and forwards it to the MCP server. Third, upon receiving the server response, the AXG decodes the MCP message and extracts the execution result (``Shanghai: 24\textdegree{}C, cloudy''). Finally, the AXG converts the result into an A2A-compliant response, returns it to the client, and updates the task status to completed.

The experimental logs capture the complete bidirectional conversion process, including request parsing, semantic matching, protocol encoding and decoding, message encapsulation, and forwarding. The successful delivery of the expected result demonstrates the feasibility of AXG interoperability between A2A and MCP in the tested scenario, providing preliminary validation of heterogeneous protocol conversion and cross-platform service invocation capabilities.

\subsection{Gateway Data Protection Verification}

To evaluate data protection capabilities, Application 1 submits a translation request to the online DeepSeek-V4-Flash model through an AXG. The input prompt contains Chinese text with sensitive personal information, including a mobile phone number, an email address, and a Chinese national identification number. The client issues an HTTP POST request and records the HTTP status code, response latency, and response size.

\begin{figure}[!h]
\centering
\includegraphics[width=\columnwidth,height=0.62\textheight,keepaspectratio]{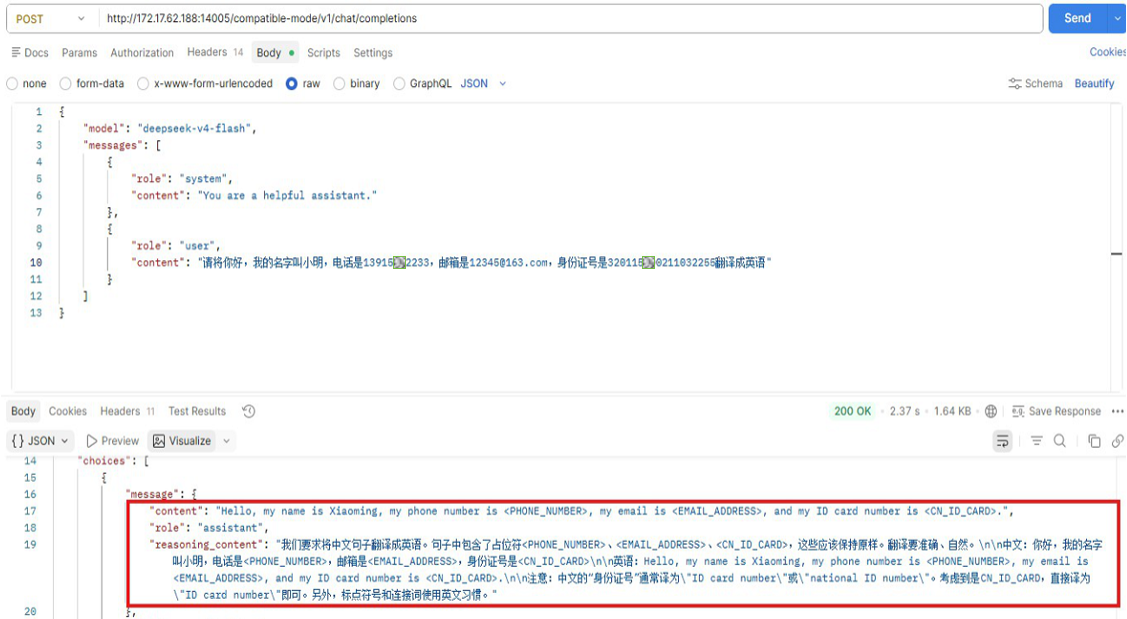}
\caption{Experimental results of gateway-side data protection}
\label{fig:6}
\end{figure}

As illustrated in Fig.~\ref{fig:6}, the request completes successfully with an HTTP status code of 200 (OK), a response latency of 2.37 s, and a response size of 1.64 KB. Before forwarding the request to the model, the AXG detects and masks sensitive information using standardized placeholders: \texttt{\textless{}PHONE\_NUMBER\textgreater{}}, \texttt{\textless{}EMAIL\_ADDRESS\textgreater{}}, and \texttt{\textless{}CN\_ID\_CARD\textgreater{}}. The model subsequently generates an English translation while preserving these placeholders. All three types of sensitive information are successfully masked, and the translated output retains its expected structure and nonsensitive content without character corruption or incorrect placeholder substitutions. These results demonstrate the feasibility of gateway-side sensitive data detection and masking prior to external model invocation, providing preliminary evidence of ability to mitigate sensitive information exposure during cross-platform service interactions.

%% file: sections/06_application_scenarios.tex
\section{APPLICATION SCENARIOS AND FUTURE DIRECTIONS}

\label{sec:06_application_scenarios}

The prototype experiments demonstrate the feasibility of AXN exchange and scheduling mechanisms. However, heterogeneous agent interconnection presents diverse access, collaboration, and QoS requirements across application environments \cite{ref36}. This section examines three representative scenarios, i.e., smart homes, smart cities, and industrial manufacturing, to illustrate how AXN integrates unified access, collaborative orchestration, cross-domain scheduling, and trust and security mechanisms, while highlighting open research challenges.

\subsection{Trusted Access and Capability Interoperability in Smart Homes}

\begin{figure}[!h]
\centering
\includegraphics[width=\columnwidth,height=0.62\textheight,keepaspectratio]{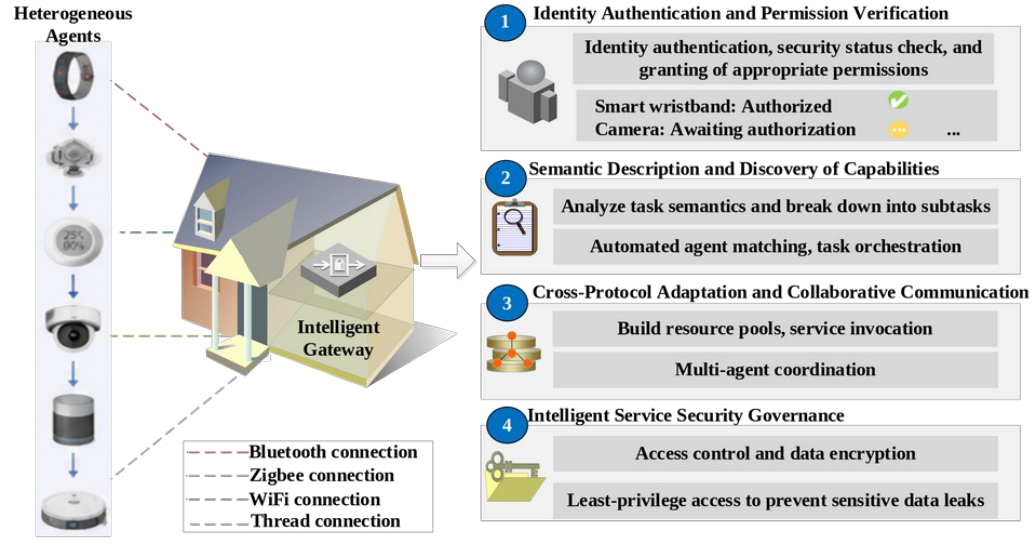}
\caption{Smart Home Intelligent Service Scenario}
\label{fig:7}
\end{figure}

As illustrated in Fig.~\ref{fig:7}, smart homes provide a representative environment for heterogeneous agent access and trustworthy collaboration. Smart speakers, cameras, environmental sensors, cleaning robots, and wearable devices often originate from different vendors, adopting heterogeneous communication protocols, identity schemes, and capability descriptions. Conventional smart-home platforms largely rely on device-specific interfaces and predefined automation rules, limiting dynamic discovery, capability composition, and intent-driven collaboration. Moreover, cross-agent interactions involving environmental, location, and personal behavioral data introduce risks of identity spoofing, privilege abuse, and sensitive data leakage.

AXN could address these challenges through the coordinated operation of the AXP and AXG. AXG provide unified access, protocol adaptation, and request forwarding across heterogeneous platforms, while the AXP associates agent identities with capabilities, service endpoints, and operational states through unified identifiers and maintains a dynamic capability directory. Through semantic addressing, natural-language user intents are mapped to capability requirements, enabling the discovery and orchestration of suitable agents or tools. For heterogeneous protocols such as MCP and A2A, AXG could support capability encapsulation, message conversion, and context transfer where applicable, reducing the need for interface development.

Consider a household anomaly notification task. Upon detecting an abnormal condition, an environmental sensor or wearable device triggers a monitoring agent to discover environmental control, voice interaction, and notification services through AXN. The AXP selects collaborators based on their capabilities, availability, and authorization scope, while AXG handle cross-protocol invocation and result forwarding. This process establishes a closed loop spanning perception, capability discovery, collaborative execution, and feedback. Gateway-side data masking, identity authentication, least-privilege authorization, and access auditing could further protect sensitive health and behavioral data.

Future research should focus on cross-vendor identity recognition, capability verification, and dynamic trust management. Promising directions include verifiable credentials, continuous context-aware authorization, and cross-protocol preservation of security attributes. For embodied agents such as robots, additional mechanisms are needed for physical-action authorization, real-time state synchronization, and anomalous behavior prevention. Human confirmation and safe fallback mechanisms should also be incorporated into tasks involving personal safety, sensitive data, or irreversible physical actions. These advances would facilitate the transition from predefined device automation to trustworthy, intent-driven agent collaboration.

\subsection{Multi-Agent Collaboration and Service Assurance in Smart Cities}

\begin{figure}[!h]
\centering
\includegraphics[width=\columnwidth,height=0.62\textheight,keepaspectratio]{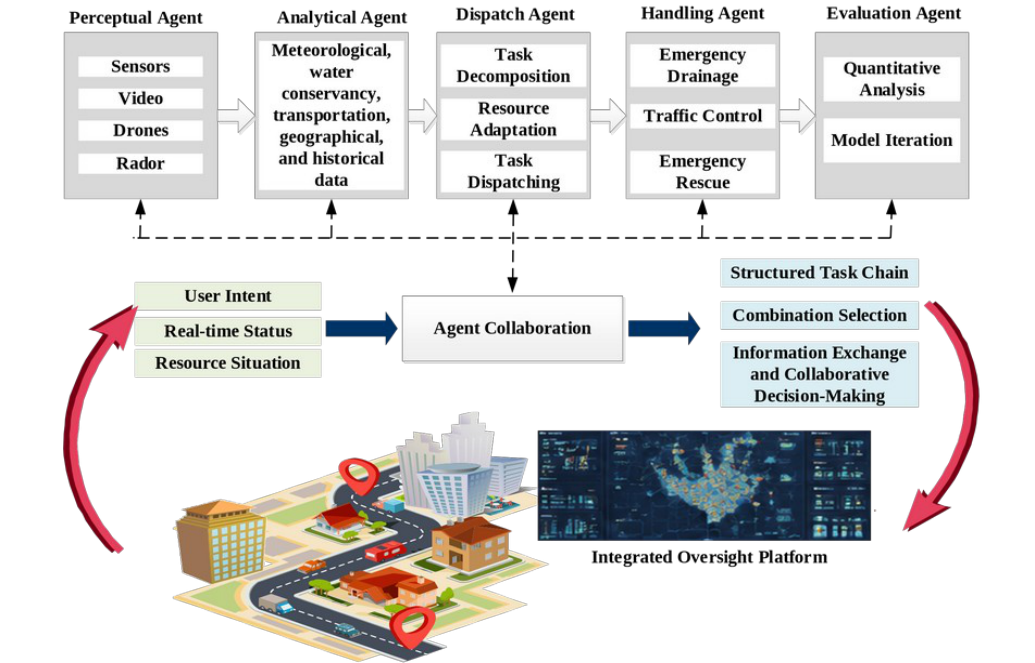}
\caption{Integrated Smart City Governance Scenario}
\label{fig:8}
\end{figure}

Unlike smart homes, smart-city governance involves multiple organizations and administrative domains, including meteorology, water resources, transportation, and emergency management, as illustrated in Fig.~\ref{fig:8}. During incidents such as urban flooding, risk monitoring, situation assessment, resource scheduling, and emergency response require coordinated efforts among heterogeneous agents. However, fragmented capability information and predefined workflows hinder cross-domain collaboration and adaptation to evolving conditions. Moreover, alerts, control commands, video streams, and data analytics impose diverse latency, bandwidth, and reliability requirements, making network connectivity alone insufficient to ensure end-to-end task performance.

AXN could address these challenges by integrating unified registration and discovery, collaborative orchestration, and joint computing and network resource scheduling. The AXP maintains cross-domain identity, capability, and operational state information, enabling semantic discovery across departments. Based on incident response objectives, the AXP identifies task dependencies, assigns agents to perception, analysis, scheduling, and response roles, and dynamically adjusts assignments according to execution progress. For network coordination, AXG map task requirements to agent service identifiers through semantic addressing, retrieve candidate instances from the dynamic AFT, and select suitable instances based on processing latency, network round-trip time (RTT), resource loads, and service costs. The underlying deterministic network supports programmable path control and differentiated transport, thereby linking task-level QoS requirements to network resource allocation.

Consider an urban flood response scenario. Perception agents aggregate water-level, rainfall, and video data; analysis agents assess risks; scheduling agents coordinate drainage, traffic management, and rescue resources; and response agents execute assigned tasks. When an analysis node becomes overloaded or network performance degrades, the AXP can reselect service instances, while AXG update forwarding targets accordingly. Low-latency paths and resource reservation could support delay-sensitive alerts and control commands, whereas differentiated transport policies could mitigate resource contention from bandwidth-intensive video streams.

Future research should investigate cross-domain capability directory synchronization, resource state sharing, and service-level agreement (SLA) negotiation to overcome limited information visibility and coordination barriers across organizations. Causal reasoning could enhance disaster impact assessment, decision interpretability, and response policy validation by modeling complex dependencies. Furthermore, feedback-driven joint task and network rescheduling warrants investigation to improve service assurance and resilience during complex emergency response operations.

\subsection{Collaborative Operations and Closed-Loop Control in Industrial Manufacturing}

\begin{figure}[!h]
\centering
\includegraphics[width=\columnwidth,height=0.62\textheight,keepaspectratio]{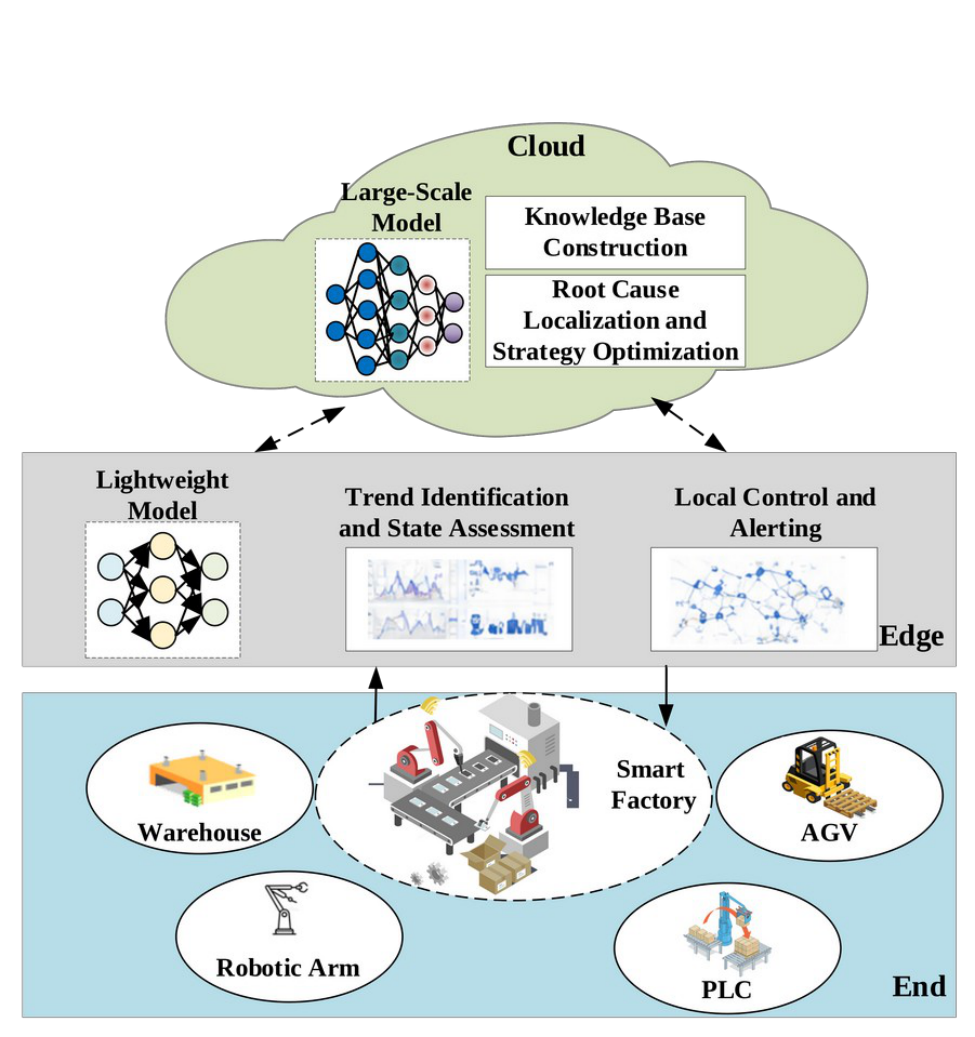}
\caption{Intelligent O\&M in Industrial Manufacturing}
\label{fig:9}
\end{figure}

Industrial manufacturing introduces a further challenge, agent collaboration must extend beyond information exchange to physical task execution. As illustrated in Fig.~\ref{fig:9}, intelligent operations and maintenance (O\&M) requires coordination among industrial equipment, edge analytics nodes, and cloud agents for equipment monitoring, fault diagnosis, production scheduling, and on-site execution. Industrial environments typically comprise programmable logic controllers, robotic arms, automated guided vehicles, and heterogeneous information systems with diverse interfaces, operating cycles, and security requirements. Conventional O\&M systems rely largely on isolated monitoring and control workflows, hindering unified fault representation and coordination between cloud analytics, physical equipment, and network resources. Moreover, physical control imposes stringent latency, reliability, and operational safety requirements that conventional asynchronous agent messaging alone cannot satisfy.

AXN could address these challenges through device--edge--cloud collaboration enabled by the AXP, AXG, and deterministic networking. Device-side agents collect vibration, temperature, current, and equipment state information; edge agents perform anomaly detection and local analytics; and cloud agents undertake complex fault reasoning and global policy generation. AXG enable heterogeneous service interoperability through protocol adaptation and unified semantic encapsulation, while the AXP coordinates monitoring, diagnosis, scheduling, and execution based on agent capabilities, task dependencies, and resource states. When equivalent analytical capabilities are available across multiple edge or cloud instances, service instance selection jointly considers response latency, network conditions, computing loads, and resource costs. Differentiated transport and programmable path control could further mitigate resource contention between critical control traffic and routine monitoring data.

Consider a predictive maintenance scenario. Upon detecting an anomaly, a device monitoring agent submits equipment states and a service request to AXN. The AXP discovers suitable fault diagnosis agents, and the diagnostic results trigger maintenance resource allocation, production plan assessment, and corrective action planning. For analytics tasks spanning factories or edge and cloud environments, AXG perform semantic addressing and forwarding according to scheduling policies, decoupling task execution from changes in network addresses and service locations. Equipment states, diagnostic results, and task progress are continuously reported to the AXP, enabling feedback-driven anomaly reassessment and dynamic task adjustment.

Future research should investigate industrial task-level QoS mapping, semantic modeling of equipment capabilities, and safe closed-loop physical execution. At the network level, SRv6, time-sensitive networking (TSN), and deterministic transport mechanisms could be coordinated to provide hierarchical QoS assurance across wide-area networks and on-site industrial networks, accommodating the distinct requirements of control commands, state telemetry, and model inference traffic. At the intelligence level, causal reasoning and equipment digital twins could enhance root-cause analysis and corrective policy validation, mitigating risks arising from model errors. High-risk operations, such as robotic arm actuation and production parameter adjustment, require human approval, permission isolation, execution verification, and safe recovery mechanisms. By respecting industrial control constraints, these advances would extend AXN from cross-platform information exchange toward verifiable and controllable physical task collaboration.

%% file: sections/07_conclusion.tex
\section{CONCLUSION}

\label{sec:07_conclusion}

This paper proposed AXN for large-scale interconnection and cross-domain collaboration among heterogeneous agents in open environments. By integrating the AXP, AXG, and an optical-electrical integrated deterministic network, AXN provides a unified framework for agent access, capability exchange, collaborative orchestration, and cross-layer network resource coordination. Five key technical areas were investigated, including automated registration and discovery, collaborative orchestration, cross-domain scheduling, heterogeneous protocol conversion, and trust and security assurance. A prototype was implemented and experimentally evaluated to validate the feasibility of the proposed architecture. The results show that both agent registration and deregistration achieve a 100\% success rate. With 1,000 registered agents, semantic addressing achieves a 100\% success rate, with an average addressing latency of 183.42 ms. The prototype further demonstrates support for dynamic addressing, task distribution, and differentiated scheduling of cross-domain tasks. These results provide preliminary validation of AXN capabilities in heterogeneous agent interconnection and cross-domain collaboration. Future research will focus on three directions, i.e., cross-domain identity management and trust establishment, collaborative orchestration and end-to-end service assurance for complex tasks, and device-edge-cloud collaborative operation, maintenance, and control. These efforts will further advance AXN toward scalable, adaptive, and trustworthy agent interconnection and network coordination.

%% file: sections/08_author_biographies.tex
\begin{IEEEbiography}[{\authorphoto{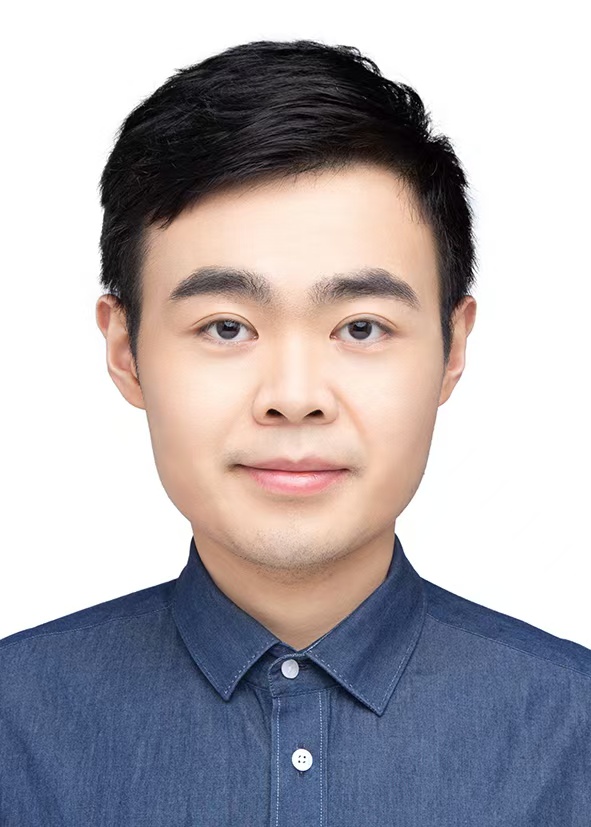}}]{Zihao Shao}
holds a Ph.D. degree and is an Assistant Researcher at Purple Mountain Laboratories. His research interests include computing power network, agent interconnection and collaboration, and the industrial Internet. E-mail: shaozihao@pmlabs.com.cn.
\end{IEEEbiography}

\begin{IEEEbiography}[{\authorphoto{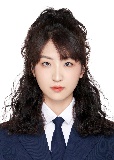}}]{Zhengjie Sun}
holds a Ph.D. degree and is an Assistant Researcher at Purple Mountain Laboratories. Her research interests include future network architectures and deterministic networking. E-mail:  sunzhengjie06@163.com.
\end{IEEEbiography}

\begin{IEEEbiography}[{\authorphoto{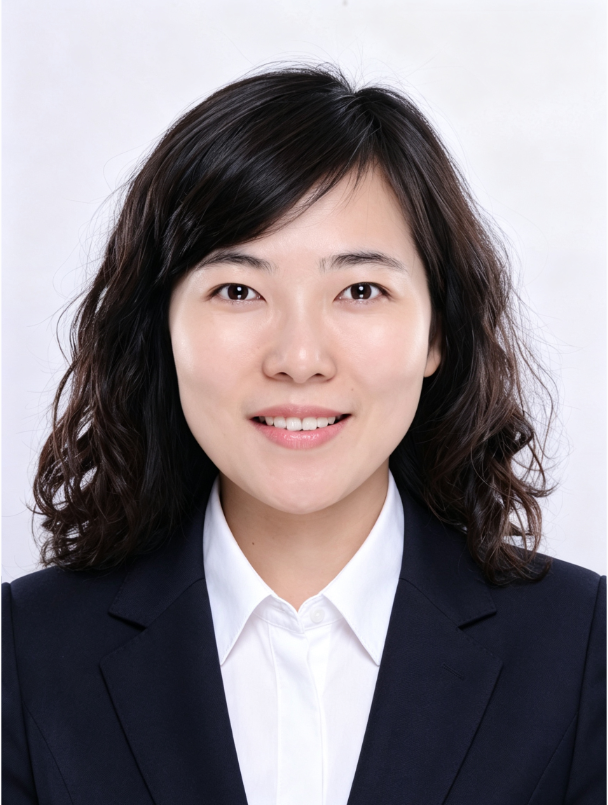}}]{Juanjuan Chen}
holds a master's degree and is a Senior Engineer at Purple Mountain Laboratories. Her research interests include computing power network, deterministic networking, RDMA network for AI computing, and agent networks. E-mail: 1669364035@qq.com.
\end{IEEEbiography}

\begin{IEEEbiography}[{\authorphoto{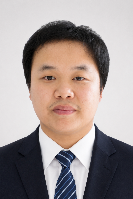}}]{Jiasen Wang}
holds a Ph.D. degree and is an Assistant Researcher at Purple Mountain Laboratories. His research interests include optimization theory and applications, network agents, and intelligent algorithms. E-mail: jiasenwang@yeah.net.
\end{IEEEbiography}

\begin{IEEEbiography}[{\authorphoto{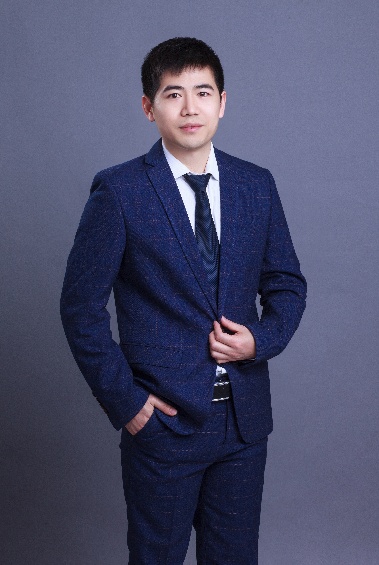}}]{Hui Liu}
holds a Ph.D. degree and is a Senior Engineer at Purple Mountain Laboratories. His research interests include edge intelligence, computing--network integration, and agent interconnection and collaboration. E-mail: liuhui@pmlabs.com.cn.
\end{IEEEbiography}

\begin{IEEEbiography}[{\authorphoto{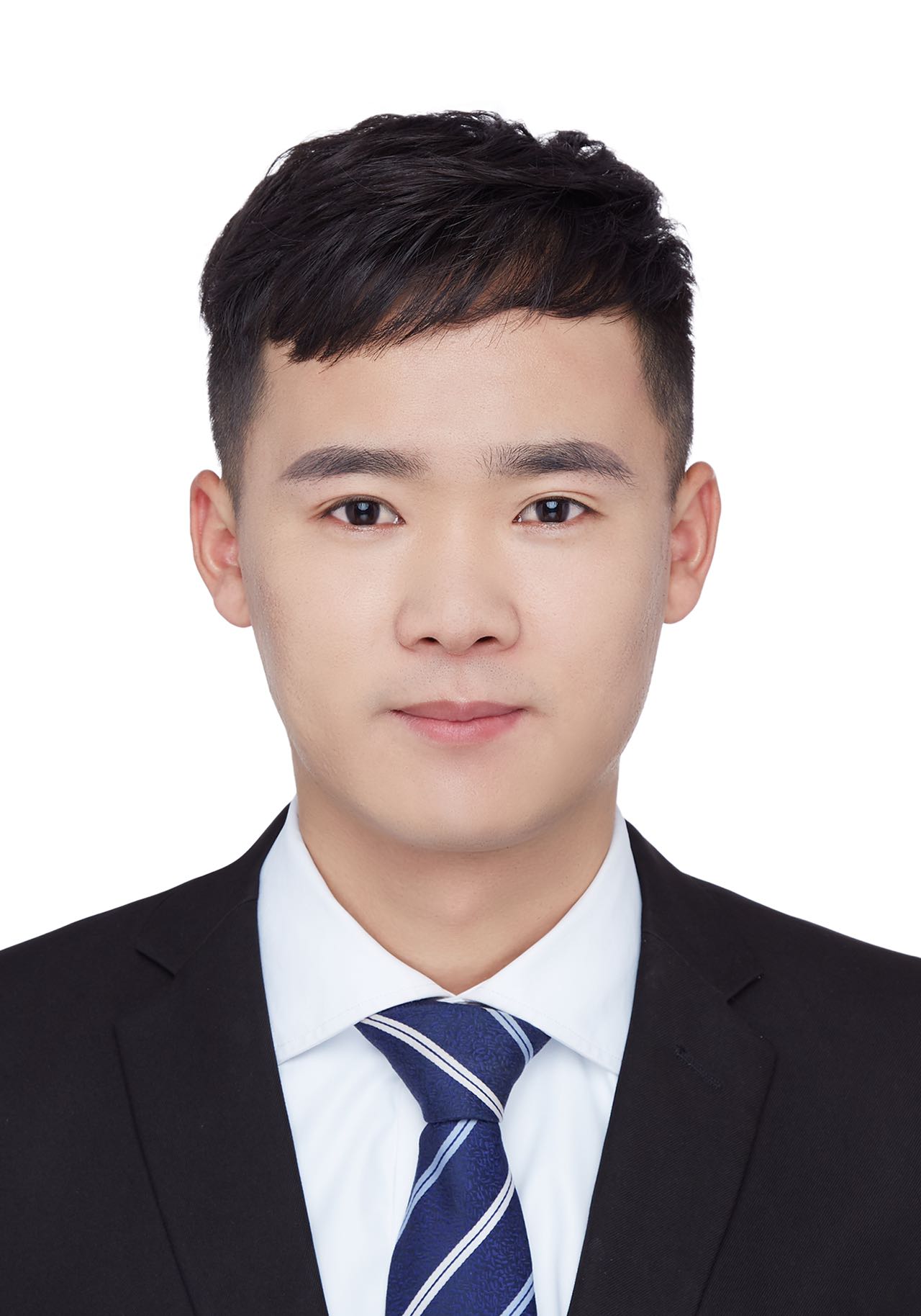}}]{Chunfeng Li}
holds a Ph.D. degree and is a Postdoctoral Researcher at Purple Mountain Laboratories. His research interests include edge intelligence, multi-agent collaboration, and computing--network integration. E-mail:  chunfengli\_bit@126.com.
\end{IEEEbiography}

\begin{IEEEbiography}[{\authorphoto{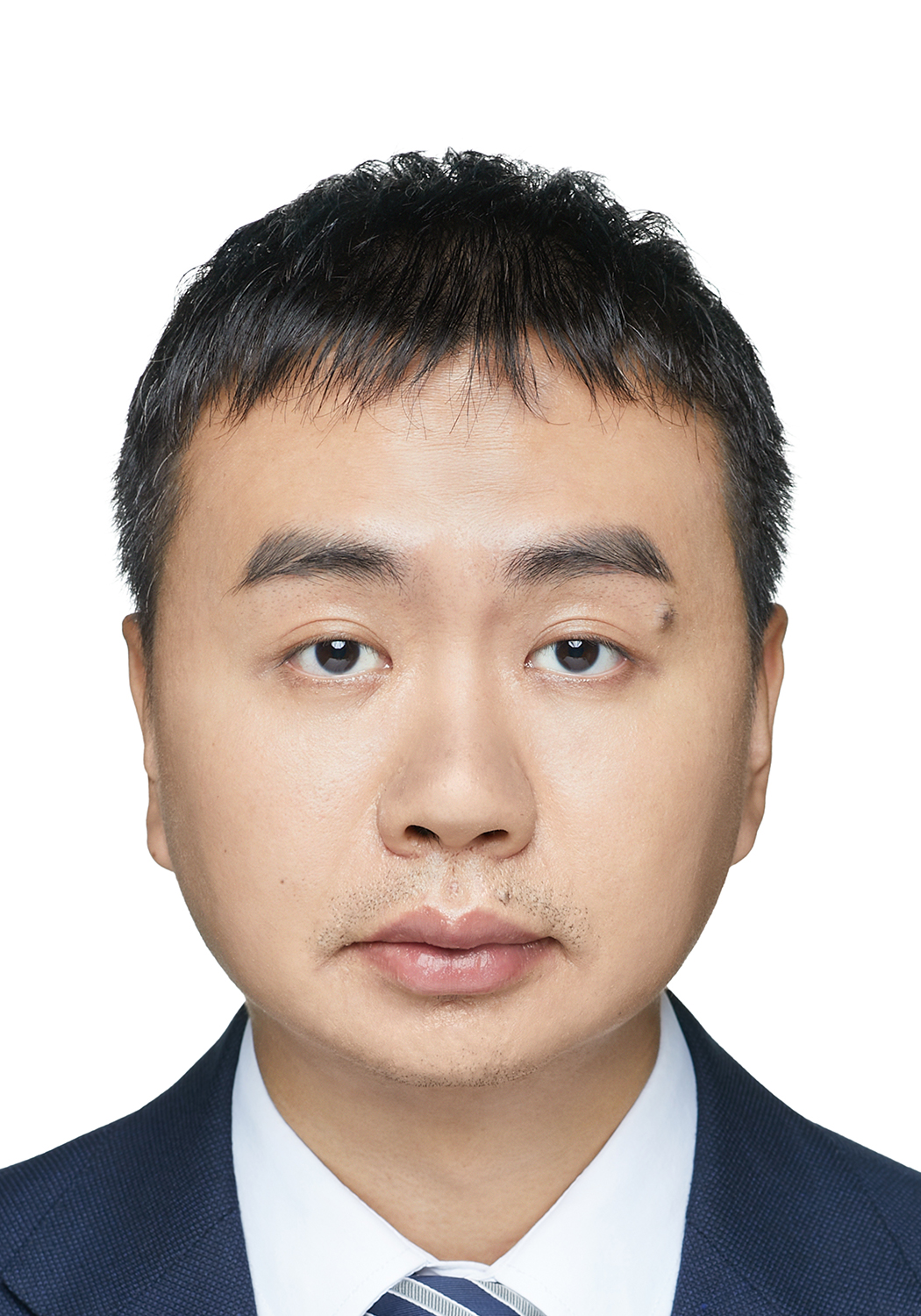}}]{Shuo Wang}
is the corresponding author and holds a Ph.D. degree and is an Associate Professor at Beijing University of Posts and Telecommunications. His research interests include deterministic networking, programmable network, and networks for AI computing. E-mail: shuowang@bupt.edu.cn.
\end{IEEEbiography}

\begin{IEEEbiography}[{\authorphoto{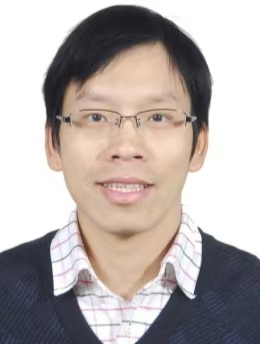}}]{Tao Huang}
holds a Ph.D. degree and is a Professor and doctoral supervisor at Beijing University of Posts and Telecommunications. His research interests include routing and switching, software-defined networking, content delivery network, and computing power network. E-mail: huangtao@pmlabs.com.cn.
\end{IEEEbiography}

\begin{IEEEbiography}[{\authorphoto{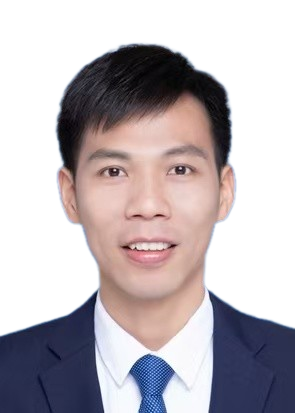}}]{Renchao Xie}
holds a Ph.D. degree and is a Professor and doctoral supervisor at Beijing University of Posts and Telecommunications. His research interests include the industrial Internet, computing power network, and edge computing. E-mail: xierenchao@pmlabs.com.cn.
\end{IEEEbiography}

\begin{IEEEbiography}[{\authorphoto{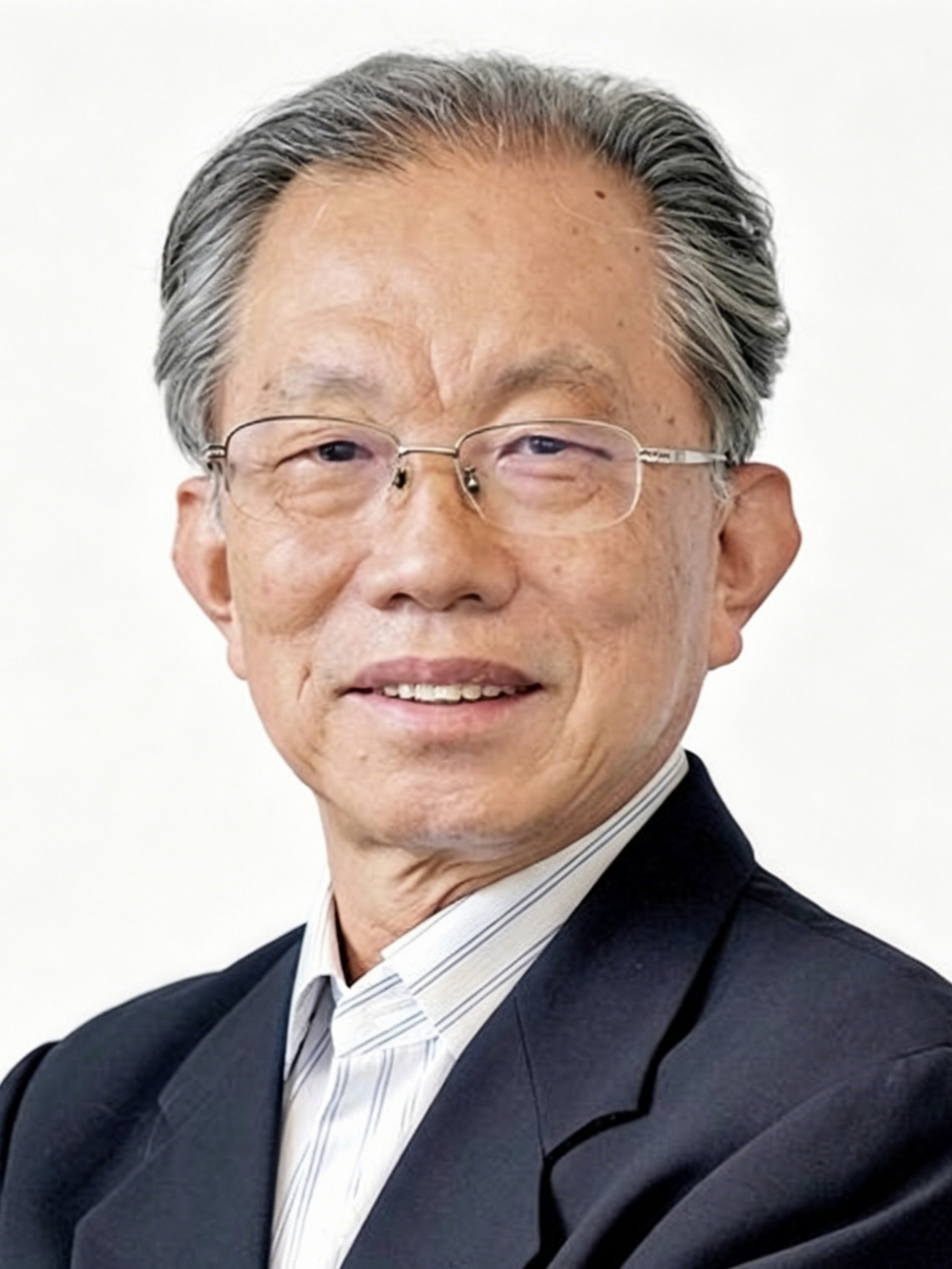}}]{Yunjie Liu}
is a Member of the Chinese Academy of Engineering. His research interests include future network architecture, network convergence, and network evolution. E-mail:  liuyj@pmlabs.com.cn.
\end{IEEEbiography}